\documentclass[sigconf]{acmart}

\usepackage{hyperref}
\usepackage{xcolor}
\hypersetup{
  colorlinks=true,
  linkcolor=blue,     
  citecolor=green,    
  urlcolor=magenta    
}

\usepackage{multirow}
\usepackage{booktabs,colortbl,xcolor,array}
\definecolor{sensneutral}{RGB}{212,211,204}  
\definecolor{sensblue}{RGB}{42,120,214}      
\definecolor{sensred}{RGB}{227,73,72} 

\usepackage{enumitem}
\usepackage{subcaption}

\newcommand{\re}[1]{\textcolor{black}{{#1}}}

\usepackage{xcolor}

\definecolor{takeawaybg}{RGB}{245,245,245}
\newsavebox{\TakeawayText}
\newsavebox{\TakeawayRow}
\newlength{\TakeawayHeight}
\newlength{\TakeawayDepth}
\newcommand{\TakeawayBox}[1]{%
  \par\addvspace{6pt}%
  \begingroup
  \setbox\TakeawayText=\vbox{%
    \hsize=\dimexpr\linewidth-20pt\relax
    \linewidth=\hsize
    \parindent=0pt \parskip=0pt
    \interlinepenalty=0 \clubpenalty=0 \widowpenalty=0 \brokenpenalty=0
    \noindent\ignorespaces#1\par
  }%
  \splittopskip=0pt \splitmaxdepth=\maxdimen
  \vbadness=10000 \vfuzz=\maxdimen
  \setlength{\TakeawayHeight}{.76\baselineskip}%
  \advance\TakeawayHeight by 6pt
  \loop
    \setbox\TakeawayRow=\vsplit\TakeawayText to \baselineskip
    \setbox\TakeawayRow=\vbox{\unvbox\TakeawayRow}%
    \setlength{\TakeawayDepth}{.24\baselineskip}%
    \ifvoid\TakeawayText \advance\TakeawayDepth by 6pt\fi
    \nointerlineskip
    \hbox to \linewidth{%
      \rlap{{\color{takeawaybg}\vrule width\linewidth height\TakeawayHeight depth\TakeawayDepth}}%
      \hskip10pt\box\TakeawayRow\hfil
    }%
  \ifvoid\TakeawayText\else
    \ifdim\TakeawayHeight>\baselineskip \nobreak
    \else\ifdim\ht\TakeawayText<1.4\baselineskip \nobreak
    \else\penalty0 \fi\fi
    \setlength{\TakeawayHeight}{.76\baselineskip}%
  \repeat
  \endgroup
  \par\addvspace{6pt}%
}

\AtBeginDocument{%
  }

\copyrightyear{2027}
\acmYear{2027}
\setcopyright{cc}
\setcctype{by}
\acmConference[CHI '27]{Proceedings of the 2027 CHI Conference on Human Factors in Computing Systems}{May 10--14, 2027}{Pittsburgh, PA, USA}
\acmBooktitle{Proceedings of the 2027 CHI Conference on Human Factors in Computing Systems (CHI '27), May 10--14, 2027, Pittsburgh, PA, USA}
\acmDOI{10.1145/3856830.3876677}
\acmISBN{979-8-4007-3071-9/2027/05}

\begin{document}

\title{Understanding Interdependent Privacy in LLM Use}




\author{Xiao Zhan}
\orcid{0000-0003-1755-0976}
\affiliation{%
  \institution{University of Cambridge}
  \city{Cambridge}
  \country{United Kingdom}}
\email{xz603@cam.ac.uk}

\author{Hana Kopecka}
\orcid{0000-0002-5241-4892}
\affiliation{%
  \institution{VRAIN, Universitat Politècnica de València}
  \city{Valencia}
  \country{Spain}
}
\email{hkopeck1@upv.es}

\author{Guangzhi Sun}
\orcid{0000-0002-5886-056X}
\affiliation{%
  \institution{University of Cambridge}
  \city{Cambridge}
  \country{United Kingdom}
}
\email{gs534@cam.ac.uk}

\author{Jose Such}
\orcid{0000-0002-6041-178X}
\affiliation{%
\institution{INGENIO (CSIC-Universitat Politècnica de València)}
\city{Valencia}
\country{Spain}}
\email{jose.such@csic.es}

\renewcommand{\shortauthors}{Zhan et al.}

\begin{abstract}



Everyday use of large language models (LLMs) often involves information about people beyond the user, raising interdependent privacy concerns. We investigate how users disclose others' information and understand its privacy implications through a mixed-methods survey of 527 LLM users, grounded in specific disclosure incidents using the Critical Incident Technique. We show how others’ information enters LLM interactions across interpersonal, medical, and occupational domains, and how participants commonly framed these disclosures around urgent practical, caregiving, and emotional goals, with privacy considerations \re{rarely mentioned in their initial accounts but becoming more apparent when prompted to consider the affected person's perspective.} 
We identify a gap between responsibility and control: users see themselves as responsible for protecting others' privacy yet effective control lies largely with platforms. We position interdependent privacy as a top-level concern for LLM design and governance, calling for context-sensitive consent approaches, accountability aligned with control, and technical and conceptual work to protect affected people throughout the data lifecycle.


\end{abstract}




\maketitle

\section{Introduction}
\label{sec:intro}

Users increasingly rely on large language model (LLM)-powered systems across everyday contexts -- from workplace writing (e.g., revising emails) to personal sensemaking and emotional support~(e.g., \cite{kim2025beyond,liang2025widespread,chatgpt2025wikipedia,miura2025understanding,10.1145/3747588,fakhoury2024llm,wang2024large}). In these interactions, users often disclose information about \textbf{other people} (e.g., family members, romantic partners, supervisors, coworkers) who are not direct participants in the interaction. 
Such disclosures can occur both \textit{explicitly}, through user-provided inputs about others (e.g., textual descriptions, uploaded photos, or other media), and \textit{implicitly}, as LLM-powered systems are increasingly entrusted with tasks that access, process, or act upon data related to people beyond the primary user. Emerging evidence~\cite{zhang2024s,mireshghallah2024trust,zhang2025dark,Ma2026privacy} suggests that disclosures involving other people are increasingly common across LLM-mediated interactions. They commonly arise in conversational settings, where users include personally identifiable information (PII) about others during routine interactions with systems like ChatGPT~\cite{zhang2024s,mireshghallah2024trust}. They are further amplified in more intimate and social contexts, such as romantic or companion applications, where interactions often involve colleagues, family members, and shared photos or other media~\cite{zhang2025dark,Ma2026privacy}. Moreover, this can happen with LLM-based agents that access a user's emails, documents, calendars, or the web to complete tasks on their behalf~\cite{agentdam2025,shao2024privacylens}. In such cases, these systems may process or disclose information not only about the primary user, but also about other people whose information appears in the data they handle. 

Privacy research in human–computer interaction (HCI) has long examined situations in which one person's technology use affects the privacy of others, commonly discussed under the umbrella of \textbf{\textit{interdependent privacy (IDP)}}~\cite[e.g.,][]{barth2006privacy,humbert2019survey,biczok2013interdependent,such2017photo,such2018multiparty,such2016resolving,10.1145/3419249.3420164,bystanderreview,ahmad2020tangible,hasan2020automatically}. This line of work, developed primarily in the context of online social networks (OSN)~\cite[e.g.,][]{such2017photo,such2018multiparty,such2016resolving,hasan2020automatically} and smart home technologies~\cite[e.g.,][]{{10.1145/3419249.3420164,bystanderreview,ahmad2020tangible}}, shows that affected individuals are often placed in a passive and dependent position, with their privacy shaped largely by the primary user's decisions. Diverging preferences can also lead to interpersonal conflict, breaches of trust, and other interpersonal harms.

Although a growing body of research has begun to draw attention to IDP in LLM-powered systems~\cite[e.g.,][]{zhan2024beyond,li2024human,hussain2026idp,zhan2025protecting,lin2025wearvox}, the literature has largely either focused on detecting or distinguishing multiple people within a specific modality, or simply noted that users disclose information about others in these interactions, without empirically examining their perceptions and reasoning, both at the time of disclosure and in retrospect. To address this gap, we conduct an empirical user study of IDP in daily LLM use, examining what users disclose about others (\textbf{affected people}\footnote{In this paper, we use ``affected people/person'' to refer to individuals other than the primary user whose personal information is disclosed to or processed by the LLM during the primary user's interactions. We adopt this \re{deliberately broad term} because IDP in LLM use lacks established terminology. We return to the limitations of existing terms and to what a more precise vocabulary might require in \S\ref{sec-discussion:revisiting-concepts}.}),
the interpersonal and situational contexts of the disclosure, and how users understand, justify, and retrospectively evaluate its privacy implications. We address the following research questions (RQs):


\textbf{RQ1:} \textit{What are the patterns and characteristics of disclosing information about affected people in LLM interactions?}

\textbf{RQ2:} \textit{How do users reason about affected people's privacy at the time of disclosure and in retrospect?}


\textbf{RQ3:} \textit{How do users understand responsibility, control, and possibilities of remedy after disclosure?}


To answer these RQs, we surveyed 527 LLM users in the US and UK who had previously shared another person's information with an LLM system. Following a critical-incident approach, we asked participants to describe their such interactions, combining open-ended descriptions with closed-ended questions, covering topics on the information disclosed, perceived sensitivity and identifiability, permission-seeking, responsibility, and their perceived ability to mitigate or repair potential harms.

Our research makes the following contributions: (1) We reveal how information about others enters LLM interactions across diverse domains and often blends with the users' own information. (2) We show how practical, caregiving, and emotional goals create interdependent privacy tensions: users’ efforts to seek help for themselves or others can conflict with affected people’s privacy interests.
(3) We identify a responsibility–control gap: users hold themselves primarily responsible for protecting affected people's privacy but lack the means to act on it, while platforms bear less of the perceived accountability. (4) \re{We situate these findings alongside IDP research in smart homes and OSNs, identifying both familiar power asymmetries and distinctive challenges arising from the breadth, invisibility, and contextual entanglement of disclosures in LLM interactions}. (5) Drawing on these findings, we outline implications for making IDP a top-level concern in LLM design and governance.


\section{Background and Related Work}
\label{sec:related}

\subsection{LLM-Based Interactions}
\label{sec:llms-categories}

IDP issues may arise across a wide range of LLM-mediated interactions. To reflect this breadth, we consider several common forms: (1) general-purpose chat interfaces such as ChatGPT~\cite{chatgpt2025wikipedia} or Gemini~\cite{gemini2025wikipedia}; (2) LLM-powered features embedded in domain-specific applications
~(e.g., \cite{montagna2024llm,tao2026llm,copilot}); (3) content generation or editing tools for documents, images, or videos~(e.g., \cite{yang2025autoslides,sora,nanobanana,li-etal-2025-instructany2pix}); (4) social or companion LLM apps (e.g., Replika~\cite{Replika}, Nomi~\cite{Nomi}); and (5) agentic assistants that support planning, coordination, or software control~(e.g., \cite{agentdam2025,openclaw,kim2026your}). These systems vary in how others' information becomes involved, 
the kinds of data involved, the degree of system access, and whether affected people are aware of or able to consent to such involvement.

\subsection{Interdependent Privacy Outside of LLMs}

\re{\paragraph{Communication Privacy Management (CPM) Theory and IDP} CPM theory explains how people regulate access to private information through privacy rules and boundaries~\cite{petronio2002boundaries,petronio2013brief,petronio2020conceptualization}. When private information is disclosed, recipients become ``co-owners'' who share responsibility for its subsequent management, although their rights and authority over the information may differ. Breakdowns in boundary coordination or conflicting privacy expectations can lead to boundary turbulence~\cite{petronio2002boundaries,petronio2013brief,petronio2020conceptualization}. Prior work has applied and extended CPM to digital and human--AI settings. Studies of screenshot collection and sharing have examined how interpersonal privacy rules and platform affordances shape the redistribution of private and co-owned information~\cite{ingber2025understanding}. \citeauthor{shore2025platform}~\cite{shore2025platform} further extended CPM by conceptualising platforms as privacy rulemakers, highlighting how platform design and trust shape privacy management. Research has also applied CPM to conversational agents and human--AI interactions, examining how privacy expectations and disclosure decisions are shaped by social interactivity, algorithm awareness, privacy controls, and perceived AI agency~\cite{sannon2020just,craig2025human,dey2026privacy,Ma2026privacy}. Building on this body of work, CPM provides a useful lens for understanding interdependent disclosure in LLM use, particularly the management of privacy boundaries, rights, and responsibilities across users, affected people, and platforms.}




\paragraph{IDP in Smart Home Technologies.} A growing body of work has examined interdependent, or more specifically, bystander privacy in smart homes, where always-on devices capture data from anyone who is present~\cite{10.1145/3419249.3420164,yao2019privacy,bystanderreview,ahmad2020tangible,bernd2020bystanders,he2026investigating,frik2025cares}. \citeauthor{bystanderreview}'s review~\cite{bystanderreview} shows that bystanders range from family members and tenants to visitors to passersby, 
and concern depends less on what is collected than on the social relationship: closer ties bring more comfort, while weaker or asymmetric relationships, such as domestic workers, bring more unease~\cite{ahmad2020tangible,bystanderreview}. This has also been framed through contextual integrity, where discomfort stems from data moving from a domestic context into unfamiliar ones such as a vendor's cloud~\cite{apthorpe2018discovering}. In response, researchers have proposed tangible mechanisms such as visible switches or indicator lights, letting bystanders perceive and sometimes act on device activity~\cite{ahmad2020tangible}.


\paragraph{IDP in Online Social Networks.}
Another line of work has examined interdependent privacy in photos shared on OSNs such as Facebook and Instagram. One strand frames this as a problem of \textit{multiparty privacy}, in which a single photo implicates multiple individuals whose sharing preferences may diverge and must be reconciled~\cite{such2017photo,such2018multiparty, such2016resolving,hasan2020automatically}. Studies in this strand consistently find that disclosing parties rarely consult depicted others before posting, and that OSN platforms offer only limited mechanisms—primarily tagging and post-hoc removal --- for surfacing such conflicts~\cite{besmer2010moving,hasan2018viewer}. A second strand has focused specifically on identifying bystanders in shared photos, proposing automated detection methods based on features such as facial prominence, position, and the photographer's apparent intent~\cite{hasan2020automatically,li2019hideme,niu2025not}. 


\re{Across these contexts, prior IDP research has highlighted the relational nature of privacy: individuals' privacy depends not only on their own decisions but also on the practices, preferences, and technological capabilities of others~\cite{humbert2019survey,such2018multiparty}. Recurring challenges include limited awareness, conflicting privacy preferences, difficulties in boundary coordination, and asymmetric control over personal information~\cite{bystanderreview,such2018multiparty,petronio2020conceptualization}. While existing research has examined these challenges in relation to particular sensing technologies and shared digital content, LLMs broaden the contexts in which interdependent disclosure occurs through their versatile and open-ended interactions~\cite{zhan2024beyond,zhang2024s,mireshghallah2024trust}. Their capabilities for information inference, generation, retention, and reuse further complicate how information about others can be identified, protected, and controlled~\cite{staab2024beyond,shao2024privacylens,carlini2021extracting,wang2025unveiling}.} 

\subsection{IDP in LLM Systems}

Although IDP has not yet been studied systematically in LLM-mediated interactions, a growing number of studies have noted related concerns. Earlier provocations~\cite{zhan2024beyond,li2024human} 
identified IDP as an emerging concern in LLM use and called for more targeted, human-centred research.


Several empirical studies have since documented users' growing concern. Analysing real-world ChatGPT conversations from the ShareGPT dataset\footnote{\url{https://huggingface.co/datasets/RyokoAI/ShareGPT52K}}, \citet{zhang2024s} found that users frequently disclosed information about others, with interviews revealing concerns about becoming the subject of such disclosures. Similar anxieties emerged in Reddit discussions~\cite{ali2025understanding} around risks such as healthcare providers uploading patient data to ChatGPT. These risks may be particularly significant in applications encouraging intimate disclosure, including mental-health support~\cite{guo2025exploring} and companion apps~\cite{Ma2026privacy}, where personal discussions often reveal information about others.

System-oriented research reveals complementary risks. A walkthrough study of six conversational LLM platforms~\cite{li2026privacy} found ambiguity around data ownership and governance, creating conditions in which interdependent-privacy violations may occur. At the model level, the IDP benchmark constructed from synthesised interdependent-privacy scenarios~\cite{hussain2026idp} showed that current LLMs struggle to recognise interdependent contexts and make appropriate sharing decisions.

These risks intensify in more complex settings. Personal LLM agents with access to emails and documents may enable inferences about non-consenting third parties~\cite{kim2026your}. Multimodal systems introduce further exposure: audio-based~\cite{zhan2025protecting,lin2025wearvox} and vision-enabled LLMs~\cite{zhang2025through,xu2025privacy} can capture co-present individuals' voices and images without their awareness.

\paragraph{\textbf{Research Gap. }}Prior work has \re{identified emerging IDP concerns in LLM interactions, but we still have a limited understanding of how established IDP challenges manifest in this context and how they are shaped by the characteristics of LLM interactions. In particular, little is known about }
what users disclose, how they reason about affected people's privacy, and how they understand responsibility and control after disclosure. Studies based on public conversation data can also rarely confirm whether the disclosed information is real, or recover the perspectives of the users who shared it. \re{Our study addresses these gaps through an empirical investigation of users' actual disclosure experiences, examining both continuities with prior IDP research and challenges arising from LLM-mediated interactions.} 

\section{Methodology}
\label{sec:method}

Our RQs concern disclosures that people have actually made, associated reasoning, and the reflections that followed. This required a design capable of capturing both the distribution of such disclosures across a large sample and the situated reasoning behind individual cases. We therefore conducted a mixed-methods online survey (N=527) combining closed- and open-ended questions.

We leveraged the Critical Incident Technique (CIT)~\cite{flanagan1954critical,butterfield2005fifty}, which asks participants to recount a specific event they personally experienced rather than reason about a hypothetical scenario. CIT suited our goals because it anchors responses in a participants' single concrete experience, so judgments of sensitivity, \re{permission-seeking}, and control refer to the same real disclosure. CIT has already been successfully applied to study IDP in social media~\cite{such2017photo} and cloud services~\cite{alhelali2023multiuser}, as well as in other human-centred security research~\cite{rader2012stories,vaniea2016tales}.

The study received approval from the Cambridge University Engineering Department Ethics Committee (\#925). Study materials 
are available in the \textbf{Appendix}. 



\subsection{Survey Instruments}
\label{sec:survey-instruments}

The instrument was a questionnaire (see Appendix~\ref{app:survey}) asking participants to describe their \textit{\textbf{most recent}} LLM interaction involving another real person's information. Anchoring on the most recent incident follows CIT guidance: it avoids biasing recall toward unusually vivid or dramatic events~\cite{viergever2019critical} and better reflects how often such disclosures ordinarily arise~\cite{such2017photo}.

The questionnaire had three main blocks and a closing block. The first block captured the context and characteristics of the incident: when it occurred, which LLM system was used, the mode and purpose of use, and a free-text description. Participants also reported how many other people were involved and their relationship to each. Participants selected one focal person for subsequent questions about the information disclosed.

The second block examined awareness, permission-seeking, co-disclosure of participants’ own information, perceived sensitivity and identifiability, and de-identification measures. Participants rating the information as moderately to highly sensitive explained their decision to share it. Retrospective questions addressed privacy relevance, anticipated reactions, comfort with comparable disclosures about themselves, and information they would not want others to share.

The third block addressed responsibility, perceived consequences, and possibilities for repair after sharing. It asked who participants believed could access the shared information and how long they expected it to persist. We also assessed their perceived ability to withdraw or limit the further sharing, and the reasoning behind those perceptions. Finally, participants described how they would respond if the affected person learnt of the sharing and objected, and whether they believed the LLM system offered features to support such remedial action.

The closing block assessed participants' general dispositions using three measures: the Value of Other People's Privacy (VOPP)~\cite{hasan2023psychometric}, Internet Users' Information Privacy Concerns (IUIPC)~\cite{malhotra2004internet}, and general trust in LLM systems using three adapted items 
\cite{zhan2024healthcare,cho2020will}.

\subsection{Procedure}
\label{sec:procedure}

The questionnaire was implemented and hosted on Qualtrics\footnote{https://www.qualtrics.com/}, and participants were recruited via Prolific\footnote{https://www.prolific.com}. Prior to data collection, we obtained ethics approval from the lead author's institution, and all participants provided informed consent before participating. Eligible participants were 18 years or older, fluent in English, and currently residing in the US or UK. We further required that they had previously used LLM-powered systems and had shared information about other people through such systems. Separately, in a supplementary sample of LLM users who were not screened for prior disclosure (N=150), 87.3\% reported having disclosed another person's information to an LLM at least once (Appendix~\ref{appendix:prevalencecheck}). 

Before the main study, we conducted three pilot studies to assess survey flow, completion time, and item interpretation. In total, 60 participants completed the pilots (20 participants each), and their responses were excluded from the final analysis. Feedback from the pilots informed several refinements to the instrument. For example, some items were reworded for more natural phrasing, such as changing \textit{``they were present or co-using the LLM system''} to \textit{``we used the system together''}. We also revised the instructions in the first block to more clearly direct participants to report on their most recent sharing incident. Finally, where predefined response options appeared too restrictive, we replaced them with open-ended items to capture richer context. For instance, we finally asked participants to describe their purpose for using the LLM-based system during the sharing and to indicate who they thought was responsible for protecting the other person's privacy in an open-ended way.

The final version of our study was administered to 600 Prolific respondents between April 2026 and June 2026. Participants were compensated £4.40. Based on the average completion time of 19.2 minutes, this was equivalent to approximately £13.75 per hour.

\subsection{Data Reliability}

We implemented several measures to ensure data quality. First, we embedded two attention checks in the questionnaire. Second, we used reverse-coded items in selected Likert-scale questions to detect response patterns such as straight-lining. Third, because the questionnaire included open-ended questions, we were able to manually inspect the internal consistency, specificity, and reasoning of responses during coding. This process helped us identify and exclude anomalous submissions, including responses that exhibited characteristics potentially associated with AI assistance. This is increasingly important because generative AI can enable fraudulent respondents to fabricate plausible personal experiences and complete compensated surveys at scale~\cite{westwood2025potential}. Responses that the authors judged 
to be likely AI-generated were all excluded. 
Finally, we restricted recruitment to reputable respondents
, requiring at least 100 prior submissions and an approval rate of 98\% or higher.

\subsection{Data Analysis}
\label{sec:data_analysis}

Our questionnaire combined closed-ended and open-ended questions, which we analysed using different methods.

\subsubsection{Statistical analyses}\label{sec:statistic-method}
We conducted 
(1) descriptive statistics to summarise participants' responses; and (2) Spearman's rank correlations and logistic regression models to examine associations among survey responses. 


\subsubsection{Qualitative Coding} \label{sec:openresponse-coding}
We analysed the open-ended responses using qualitative content analysis~\cite{hsieh2005three,schreier2014qualitative}, which allowed us to systematically code a large set of short text survey responses while still identifying recurring patterns and themes across participants' accounts. Responses could receive multiple codes where applicable.

Our analysis was conducted in four phases. First, Authors 1 and 2 independently reviewed an initial sample of 50 responses, developed question-specific codebooks, and consolidated them through discussion. Authors 3 and 4 contributed to the resolution of disagreements. Second, Authors 1 and 2 piloted the agreed codebooks on a new random sample of 70 responses to assess the interpretability and applicability of the codes. Disagreements were discussed and resolved through consensus, and codes were revised when needed. Third, after the codebooks were finalised, Author 1 conducted the primary coding of the remaining responses and reviewed the initial samples to ensure that the finalized criteria were applied consistently across the dataset. Finally, Authors 2 and 3 independently cross-checked separate, non-overlapping random subsets of 105 responses each, covering a total of 210 responses (40\%). Agreement required an exact match between the complete sets of codes assigned by the review coder and the primary coder. Before discussion, exact-set agreement was 91.4\% and 93.3\%, respectively. All four authors participated in resolving disagreements and refining the affected codes. Resulting codebook refinements were applied to all affected responses.

\subsection{Participants}
\label{sec:demographics}

We recruited 600 participants and excluded 73 for data quality issues: 6 failed an attention check, and 67 showed straight-lining, suspected AI-generated responses, or answers too vague to code reliably (e.g., \textit{``I told them about the situation''}). Authors flagged potentially AI-generated responses based on generic, templated answers across multiple open-ended questions or AI-interface remnants, and collectively reviewed flagged submissions before deciding on exclusion.



Participants’ ages ranged from 18 to 72. The final sample was balanced in terms of gender and region. Demographic details are reported in Table~\ref{tab:demographics}.

\begin{table}[]
    \centering
    \small
    \caption{Participants' socio-demographic characteristics. *~e.g. home-maker, retired or disabled, **~within the next month.}
    \begin{tabular}{l|cc}
        \toprule
          &  N & \% \\
          \midrule
         \textbf{Sex}    &  \\
         \quad Female & 272& 51.6\\
         \quad Male & 255 & 48.4\\
         \textbf{Country of Residence} \\
         \quad United States   & 266 &50.5 \\
         \quad United Kingdom   & 261& 49.5 \\
          \textbf{Employment} & \\
          \quad Full-Time & 259 & 49.1\\
          \quad Part-Time & 104 & 19.7 \\
          \quad Unemployed (job seeking) & 71 & 13.5 \\
          \quad Not in paid work* &  43 & 8.2 \\
          \quad Other & 35 & 6.6\\
          \quad Unknown & 10 & 1.9\\
          \quad Due to start a new job**  &  5 & 0.9\\
         \textbf{Age} (Mdn=36) \\
         \quad 18-24 & 63 & 12\\
         \quad 25-34 & 166 & 31.5\\
         \quad 35-44 & 155 & 29.4\\
         \quad 45-54 & 67 & 12.7\\
         \quad 55-64 & 56 &10.6\\
         \quad 65+ & 20 & 3.8 \\
         \bottomrule       
    \end{tabular}
    \label{tab:demographics}
\end{table}
\section{Findings}

\begin{table*}[t]
\centering
\caption{Types of affected person data shared across relationship types.
Cell values show frequency (\textit{n}), cell shading encodes mean perceived
sensitivity (darker blue = higher sensitivity, scale 1--5).
Italicised counts indicate small counts ($n<5$). \re{Exact mean sensitivity values are provided in Appendix Table~\ref{tab:sensitivity-values}}.}
\label{tab:bystander-data}
\renewcommand{\arraystretch}{1.3}
\setlength{\tabcolsep}{0pt}
\scriptsize
\newcolumntype{C}{>{\centering\arraybackslash}m{0.88cm}}
\begin{tabular}{>{\raggedright\arraybackslash}m{3.2cm} C C| C C C C C C C | C C C C C}
\toprule
\multirow{2}{*}{\textbf{Data type of affected person}} & \multirow{2}{*}{\textbf{Total}} & \multirow{2}{*}{\textbf{\%}}
& \multicolumn{7}{c|}{\textbf{Relationship type}} & \multicolumn{5}{c}{\textbf{Modality}} \\
\cmidrule(lr){4-10} \cmidrule(lr){11-15}
 &  & 
& \textbf{Partner} & \textbf{Family}
& \textbf{Friend} & \textbf{Child}
& \textbf{Coworker} & \textbf{Client}
& \textbf{Other}
& \textbf{Text} & \textbf{Files}
& \textbf{Photos} & \textbf{Video}
& \textbf{Audio} \\
\midrule
Relationship information & \cellcolor{blue!29} 165 & 31.3\% & \cellcolor{blue!28} 57 & \cellcolor{blue!33} 51 & \cellcolor{blue!27} 33 & \cellcolor{blue!15} 8 & \cellcolor{blue!28} 7 & --- & \cellcolor{blue!31} 9 & \cellcolor{blue!20} 138 & \cellcolor{blue!23} 24 & \cellcolor{blue!32} 15 & --- & \cellcolor{blue!38} \textit{2} \\
Personal health status \& care & \cellcolor{blue!29} 137 & 26.0\% & \cellcolor{blue!30} 35 & \cellcolor{blue!32} 57 & \cellcolor{blue!23} 24 & \cellcolor{blue!28} 16 & \cellcolor{blue!5} \textit{1} & \cellcolor{blue!18} \textit{3} & \cellcolor{blue!18} \textit{1} & \cellcolor{blue!20} 112 & \cellcolor{blue!26} 34 & \cellcolor{blue!27} 22 & \cellcolor{blue!33} \textit{3} & \cellcolor{blue!38} \textit{1} \\
Medical record \& diagnosis & \cellcolor{blue!34} 126 & 23.9\% & \cellcolor{blue!36} 33 & \cellcolor{blue!35} 61 & \cellcolor{blue!29} 14 & \cellcolor{blue!35} 11 & \cellcolor{blue!35} \textit{2} & \cellcolor{blue!31} \textit{4} & \cellcolor{blue!5} \textit{1} & \cellcolor{blue!23} 94 & \cellcolor{blue!29} 45 & \cellcolor{blue!34} 19 & \cellcolor{blue!44} \textit{2} & \cellcolor{blue!38} \textit{1} \\
Career, education \& work & \cellcolor{blue!20} 103 & 19.5\% & \cellcolor{blue!25} 14 & \cellcolor{blue!24} 8 & \cellcolor{blue!14} 10 & \cellcolor{blue!13} 8 & \cellcolor{blue!19} 39 & \cellcolor{blue!22} 11 & \cellcolor{blue!20} 13 & \cellcolor{blue!14} 78 & \cellcolor{blue!17} 38 & \cellcolor{blue!11} 11 & \cellcolor{blue!22} \textit{4} & \cellcolor{blue!25} \textit{2} \\
PII (personal identifiable info.) & \cellcolor{blue!21} 72 & 13.7\% & \cellcolor{blue!24} 20 & \cellcolor{blue!26} 13 & \cellcolor{blue!19} 13 & \cellcolor{blue!12} 7 & \cellcolor{blue!20} 6 & \cellcolor{blue!35} \textit{3} & \cellcolor{blue!12} 10 & \cellcolor{blue!13} 50 & \cellcolor{blue!18} 23 & \cellcolor{blue!12} 9 & \cellcolor{blue!25} \textit{2} & \cellcolor{blue!38} \textit{1} \\
Private communication content & \cellcolor{blue!27} 46 & 8.7\% & \cellcolor{blue!27} 11 & \cellcolor{blue!44} 8 & \cellcolor{blue!29} 9 & \cellcolor{blue!5} \textit{1} & \cellcolor{blue!15} 7 & \cellcolor{blue!23} \textit{3} & \cellcolor{blue!25} 7 & \cellcolor{blue!17} 40 & \cellcolor{blue!22} \textit{5} & \cellcolor{blue!38} \textit{5} & --- & \cellcolor{blue!38} \textit{2} \\
Personal preferences \& lifestyle & \cellcolor{blue!11} 41 & 7.8\% & \cellcolor{blue!8} 9 & \cellcolor{blue!12} 9 & \cellcolor{blue!14} 11 & \cellcolor{blue!12} 6 & \cellcolor{blue!5} \textit{2} & --- & \cellcolor{blue!13} \textit{4} & \cellcolor{blue!9} 33 & \cellcolor{blue!22} \textit{5} & \cellcolor{blue!16} \textit{4} & \cellcolor{blue!50} \textit{1} & \cellcolor{blue!38} \textit{2} \\
Psychological distress & \cellcolor{blue!27} 38 & 7.2\% & \cellcolor{blue!28} 13 & \cellcolor{blue!31} 9 & \cellcolor{blue!20} 7 & \cellcolor{blue!18} \textit{3} & \cellcolor{blue!41} \textit{3} & \cellcolor{blue!18} \textit{1} & \cellcolor{blue!26} \textit{2} & \cellcolor{blue!20} 35 & \cellcolor{blue!25} \textit{1} & \cellcolor{blue!19} \textit{2} & --- & --- \\
Personal history \& life experiences & \cellcolor{blue!21} 34 & 6.5\% & \cellcolor{blue!25} 7 & \cellcolor{blue!26} 8 & \cellcolor{blue!16} 12 & \cellcolor{blue!35} \textit{1} & --- & \cellcolor{blue!9} \textit{2} & \cellcolor{blue!22} \textit{4} & \cellcolor{blue!15} 30 & \cellcolor{blue!20} \textit{5} & \cellcolor{blue!6} \textit{2} & \cellcolor{blue!1} \textit{1} & --- \\
Financial or economic information & \cellcolor{blue!28} 32 & 6.1\% & \cellcolor{blue!25} 9 & \cellcolor{blue!23} 9 & \cellcolor{blue!45} 7 & \cellcolor{blue!23} \textit{3} & --- & \cellcolor{blue!12} \textit{3} & \cellcolor{blue!35} \textit{1} & \cellcolor{blue!19} 27 & \cellcolor{blue!33} \textit{6} & \cellcolor{blue!29} \textit{3} & \cellcolor{blue!50} \textit{1} & \cellcolor{blue!50} \textit{1} \\
Mental health diagnosis & \cellcolor{blue!40} 29 & 5.5\% & \cellcolor{blue!42} 5 & \cellcolor{blue!38} 10 & \cellcolor{blue!42} 7 & \cellcolor{blue!35} \textit{4} & --- & --- & \cellcolor{blue!41} \textit{3} & \cellcolor{blue!29} 24 & \cellcolor{blue!25} \textit{4} & --- & \cellcolor{blue!50} \textit{1} & --- \\
Legal and formal matters & \cellcolor{blue!29} 27 & 5.1\% & \cellcolor{blue!18} 6 & \cellcolor{blue!35} 6 & \cellcolor{blue!31} 5 & --- & \cellcolor{blue!18} \textit{3} & --- & \cellcolor{blue!35} 7 & \cellcolor{blue!20} 22 & \cellcolor{blue!21} 9 & \cellcolor{blue!31} \textit{4} & --- & --- \\
Personality traits & \cellcolor{blue!27} 25 & 4.7\% & \cellcolor{blue!47} \textit{3} & \cellcolor{blue!29} 6 & \cellcolor{blue!35} \textit{3} & \cellcolor{blue!18} \textit{2} & \cellcolor{blue!14} 5 & \cellcolor{blue!52} \textit{1} & \cellcolor{blue!21} 5 & \cellcolor{blue!21} 23 & \cellcolor{blue!31} \textit{2} & \cellcolor{blue!25} \textit{2} & \cellcolor{blue!12} \textit{1} & --- \\
Travel information & \cellcolor{blue!17} 20 & 3.8\% & \cellcolor{blue!11} 5 & \cellcolor{blue!26} 6 & \cellcolor{blue!15} 6 & \cellcolor{blue!12} \textit{3} & --- & --- & --- & \cellcolor{blue!11} 17 & --- & \cellcolor{blue!21} \textit{3} & --- & --- \\
\bottomrule
\end{tabular}
\end{table*}


Here we report our findings concerning the prevalence and multi-person nature of disclosures about affected people (\S\ref{sec:findings-interdependent}), participants’ evaluations and protection of disclosed information (\S\ref{sec:findings-acceptable}), privacy concerns elicited through perspective-taking (\S\ref{sec:findings-perspective}), the tension between self-attributed responsibility and limited post-disclosure control (\S\ref{sec:findings-governance}), and the relationship between participants' dispositions and protective behaviours (\S\ref{sec:individual-disposition}). \re{Where relevant, concepts from privacy theories and prior privacy research, including CPM and privacy--utility trade--offs, are used to help interpret patterns in participants' accounts. The timing of reported incidents is shown in Appendix Fig.~\ref{fig:incident-dates}.} 


\subsection{Interdependent Disclosure in LLM Use}
\label{sec:findings-interdependent}


\label{sec:findings-context}

Information about affected people entered LLM systems primarily through ordinary conversational use. Most participants used ChatGPT or another OpenAI-based service (68\%), followed by Google Gemini or Bard (13\%) and Claude (9\%). Open-ended chat interfaces accounted for 84\% of instances, while content-generation or editing tools, LLM features embedded in other applications, task-oriented agents, and social or companion applications each accounted for only a small share of the sample. 

For most participants, sharing others' information was not a one-off act: 78\% had done so on multiple occasions (25\% rarely, 37\% sometimes, 16\% often). 
The affected people were mostly those participants knew well: 
adult family members (27\%), partners (22\%), friends (18\%), children (10\%), or coworkers and supervisors (10\%).

\subsubsection{Affected People's Information Spanned Intimate and Instrumental Domains}
\label{sec:findings-types}

Qualitative coding identified 14 categories of information about affected people (see Table~\ref{tab:bystander-data}). Each instance involved \re{$\approx$1.7 categories} on average, meaning that \textbf{\textit{disclosures about affected people frequently involved multiple types of information}}. The disclosures spanned both intimate domains, such as health, relationships, private communications, emotional distress, and financial circumstances, and more instrumental domains, such as work, education, travel, and administrative decisions.

Relationship information was the most frequent category (31.3\%), covering interpersonal dynamics, disagreements, and participants' interpretations of another person's behaviour. For example, one participant described a conversation with an AI companion about a strained family relationship:

\begin{quote}
\textit{``I was talking with an AI companion app (Sona) and was talking about my home circumstances and that my stepdad has been around more frequently due to being at home recovering from surgery. I also shared that we don't share a close relationship, and the reason that I don't really like being around him.''} (P174)
\end{quote}

Health-related information was another common domain. Participants shared personal health status and care information in 26.0\% of instances and medical records or diagnostic information in 23.9\%. These disclosures often arose in caregiving situations, where participants provided LLMs with clinical documents to understand a family member's condition. For instance, P358 uploaded their mother's medical letters to ChatGPT after she was diagnosed with heart disease: \textit{``The letters used confusing jargon, so I asked ChatGPT to translate them.''} 

Participants also shared psychological distress (7.2\%) and mental-health diagnoses (5.5\%), often while seeking guidance on how to respond to difficult behaviour.


Work, education, and career information appeared in 19.5\% of instances, especially when the affected person was a coworker, supervisor, or client. For instance, P41 asked ChatGPT to draft a sensitive message to an underperforming colleague.

Some disclosures included directly identifying information. Personally identifiable information (PII) appeared in 13.7\% of instances and included names, ages, contact details, hospital identifiers, and detailed employment histories. One participant uploaded their wife's Curriculum Vitae (CV), including her personal details and work history, for editing assistance (P100). Another shared their wife's email address, password, and full name to seek help after her account was hacked (P415). Private communications were shared in 8.7\% of instances, including screenshots or verbatim text messages for interpretation,
or to generate a response. For example:

\begin{quote}
\textit{``I shared that my daughter is planning a move out of state with my grandson, I shared photos of the text messages. Just to talk through how I was feeling about it and my concerns to help me figure it out in a manageable way.''} (P6)
\end{quote}

The remaining categories included personal preferences and lifestyle information (7.8\%), personal history and life experiences (6.5\%), financial information (6.1\%), legal or formal matters (5.1\%), personality traits (4.7\%), and travel information (3.8\%). These instances show that \textit{\textbf{disclosures about affected people reached across nearly every domain of participants' everyday lives}}. \re{From a CPM perspective, these varying relationships raise questions about co-ownership and the management of privacy boundaries, particularly regarding who has the authority to disclose information about others.} 

\subsubsection{Affected People's Information and Self-Disclosures Were Intertwined}
\label{sec:findings-codisclosure}


Most incidents involved one affected person (79\%), though 16\% involved two or three and 5\% involved four or more. Nearly one-third of participants also disclosed their own personal information in the same interaction. Their self-disclosures most often included identifying information (30.8\%), relationship details (21.5\%), work or education (21.5\%), personal preferences (19.2\%), and psychological states (15.1\%).

Moreover, self-disclosures either mirrored the affected person's information or served to contextualize it. In the symmetrical pattern, participants shared the same kinds of information about themselves and the affected person, as when one participant provided both their own and their sister's health and travel details while asking Gemini to prepare an itinerary and visa application (P11). In the second pattern, self-disclosure supplied the lens for interpreting the affected person's situation. P6, who uploaded messages about her daughter's planned move (\S\ref{sec:findings-types}), also shared \textit{``my thoughts and feelings about my daughter and grandbaby moving''}, 
giving the LLM her emotional perspective on the situation. \re{This illustrates how privacy boundaries, as conceptualized in CPM, can be intertwined: communicating one's own experiences may also involve disclosing private information about others. }This intertwining was more common in private communications, relationships, and emotional states than in medical records.


\TakeawayBox{%
  \textbf{Key Takeaways \& Reflections \re{on IDP Implications}:}


Our findings reveal how IDP plays out in daily LLM use. Information about others spanned interpersonal, medical, occupational, identifying, and communicative domains, often combined multiple data types, and entered the system through text, files, and other media. More importantly, these disclosures did not appear in isolation: natural-language narratives intertwined affected people’s information with users’ own experiences, interpretations, and judgments. \re{Such intertwined privacy boundaries complicate the distinction between sharing one’s own experiences and disclosing information about others.} This differs from settings where data collection is relatively bounded by particular sensing channels, as in smart homes~\cite[e.g.,][]{10.1145/3419249.3420164,yao2019privacy,bystanderreview,ahmad2020tangible,bernd2020bystanders,he2026investigating,frik2025cares}, or by discrete artifacts such as photographs in OSNs~\cite[e.g.,][]{such2017photo,such2018multiparty,such2016resolving,hasan2020automatically}. Open-ended, multi-turn LLM interaction may instead allow details about others to accumulate across conversational turns and become more easily interwoven with users’ own information and interpretations. This makes \re{information concerning affected people} difficult to isolate, complicating both pre-disclosure protections and post-disclosure controls. We further develop this distinction and its design implications in \S\ref{sec:discussion5.1} and \S\ref{sec-discussion:implications}.}

\subsection{How Participants Made Sense of Disclosing Affected People’s Information}
\label{sec:findings-acceptable}

Across participants' accounts, recognizing information as sensitive or identifiable did not reliably prevent disclosure (\S\ref{sec:findings-judgments}). Instead, participants evaluated sharing primarily in terms of the practical, caregiving, or emotional goal the LLM was expected to serve (\S\ref{sec:findings-goals}).


\subsubsection{Privacy-Relevant Judgments Did Not Set Firm Behavioural Boundaries}
\label{sec:findings-judgments}

\paragraph{Participants reported disclosures involving sensitive information.}
As shown in Table~\ref{tab:bystander-data}, perceived sensitivity varied substantially by information type and modality. 
Mental-health diagnoses received the highest mean sensitivity rating ($M_s$=3.28), followed by medical records and diagnostic information ($M_s$=2.96). Relationship information and financial data were rated as moderately sensitive ($M_s$=2.63 and $M_s$=2.59, respectively), whereas personal preferences, travel information, and work- or education-related information received comparatively lower ratings ($M_s<$2.2). Among modalities, text, which was the dominant format, received the lowest mean rating ($M_s$=2.41), followed by files ($M_s$=2.80) and photographs ($M_s$=2.86). Although less frequently shared, video ($M_s$=3.44) and audio ($M_s$=3.83) were perceived as more sensitive.

High perceived sensitivity was compatible with disclosure in the incidents captured by our study. For example, medical records were rated among the most sensitive information categories and appeared in 23.9\% of the reported incidents. A similar pattern appeared with children's information: participants often rated their children's health data as highly sensitive but still uploaded medical documents to obtain interpretation or advice.

Participants’ explanations suggest why sensitivity did not prevent disclosure. Among the 227 participants who rated the information as at least somewhat sensitive, many described \textbf{\textit{an explicit trade-off in which an immediate need or perceived benefit outweighed their privacy concerns}}. P73, for example, explained that they had \textit{``prioritised the urgent need for medical clarity [...] over the sensitivity of the data''}. Sensitivity was therefore part of participants' decision-making, but it did not independently determine whether disclosure was considered acceptable. We further examine the factors underlying these trade-offs in \S\ref{sec:findings-goals}.

\begin{figure}
    \centering
    \small
    \includegraphics[width=0.8\linewidth]{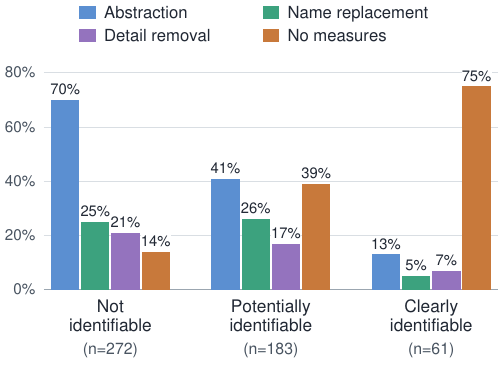}
    \small
    \caption{De-identification measures by perceived affected person's identifiability (N=516, 11 unsure responses excluded). Bars show within-group percentages; multiple selections were allowed.}
    \label{fig:identifiability-measures}
\end{figure}

\paragraph{Perceived Identifiability and Reported Protective Measures Did Not Show a Simple Correspondence}
A similar disconnect can be observed between perceived identifiability and protective action
: 
participants who believed that the affected person could be identified from the disclosed information were less likely to report taking steps to reduce identifiability (Figure~\ref{fig:identifiability-measures}). Particularly, nearly 75\% of those who regarded the affected person as clearly identifiable reported taking NO protective measures. 
Thus, the group that perceived the clearest link between the information and the person concerned did not report correspondingly greater use of redaction, omission, pseudonyms, or other safeguards. 

However, there is a competing interpretation --- 
this relationship can also be viewed as evidence that the anonymisation strategies used by respondents are effective in reducing the perceived identifiability of the affected person. In other words, those who implemented some de-identification measures shared less identifiable data as a result,
given that the majority (about 86\%) of those who shared non-identifiable data took some measure to reduce the affected person's identifiability.
Nevertheless, participants’ explanations suggest that some viewed omitting names as sufficient anonymization, while others assumed the chat was private or focused only on whether the system could formally identify the person. As a result, perceived sensitivity and identifiability may not consistently lead to protective action. 
However, it should be noted that the overall prevalence of sharing clearly identifiable information is relatively low. Only 11.8\% of respondents perceived the shared information as clearly identifiable.




\subsubsection{Immediate Goals and Assumed Containment Made Disclosure Seem Acceptable}
\label{sec:findings-goals}

Participants’ explanations show how perceived sensitivity was often outweighed by practical and emotional needs, as well as by assumptions that the interaction would remain contained. \re{This reasoning aligns with CPM's account of risk–benefit considerations in privacy rule formation: participants' judgments about the acceptability of disclosing others' information were shaped by both the anticipated benefits of disclosure and the perceived risks of further exposure~\cite{petronio2002boundaries}.}

\paragraph{Practical and caregiving needs.}
Practical or informational needs were the most common reasons for sharing other people's sensitive information (52.9\%). Participants turned to LLMs to interpret medical records, understand symptoms, draft workplace messages, compare financial or educational options, and complete administrative tasks. Sometimes, the LLM was described as the most immediately available source of help. P22 explained, \textit{``I could not go to a doctor as it was an evening on a weekend, so ChatGPT felt like the best option.''} Others described urgency, time pressure, or the absence of an accessible professional alternative. P56 characterized their circumstances as \textit{``desperation''}, involving an upcoming operation, the need to prepare a will, and \textit{``having no one to discuss it with at the time''}.

Caregiving also provided a normative justification. Participants often framed the disclosure as helping the affected person, such as understanding a relative's condition, preparing for a medical appointment, or supporting a distressed family member.  Here, participants considered the anticipated benefit to the affected person as sufficient to justify sharing their information.

\paragraph{Emotional and interpersonal needs.}
Emotional coping was the second most common rationale (18.9\%). Participants described using the LLM to vent, seek reassurance, interpret another person's behaviour, or resolve a relationship conflict that they felt unable to discuss elsewhere. 
In these instances, the affected person’s information was folded into the participants’ own effort to manage a difficult situation, making disclosure feel justified even without consultation with the affected person.

\paragraph{Anonymity, trust, and assumed containment.}
Participants also justified disclosure by treating the interaction as anonymous, private, or contained. Among those who explained why they shared sensitive information of others, 15.9\% cited perceived anonymity and 14.5\% referred to trust in the platform. 
Others assumed that seemingly private, one-to-one conversations would remain contained.

These assumptions also shaped how participants assessed the potential consequences of sharing other people's information. Most described little or no likely harm, commonly believing that the information was insufficient to re-identify the affected person (36.1\%). A further 13.5\% had not considered possible consequences at all, and 12.3\% treated the LLM interaction as inherently private and therefore unlikely to produce real-world effects. Some framed the disclosure as authorized by a professional role or institutional policy, describing it as \textit{``part of the job''} (P354) or noting that they had \textit{``followed company policy''} (P423). Others focused only on beneficial consequences, weighing the expected benefit to the affected person more heavily than any potential risk. 

Participants’ accounts frequently combined immediate goals with assumptions that the interaction was private or contained. \re{Viewed through CPM's notion of privacy boundaries~\cite{petronio2002boundaries,petronio2013brief}, these accounts suggest that participants perceived the LLM interaction as a bounded communicative space.} They focused on immediate task completion, while downstream exposure remained abstract or outside the interaction’s frame.

\subsubsection{\re{Seeking Permission} Was Rare and Contingent on Purpose and Relationship}
\label{sec:findings-consent}

\begin{figure}
    \centering
    \includegraphics[width=0.85\linewidth]{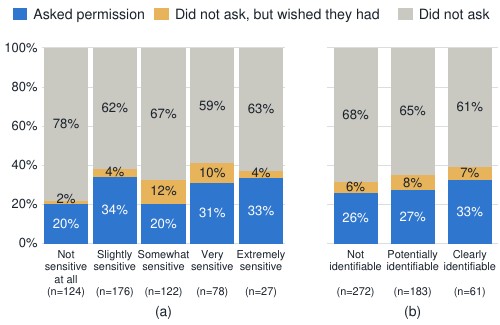}
    \caption{\re{Permission}-seeking behaviour by perceived sensitivity (a, left) and identifiability (b, right) of disclosed information.}
    \label{fig:consent-comparison}
\end{figure}


Beyond the factors that made disclosure seem acceptable or justifiable, participants rarely treated \re{permission-seeking} as a prerequisite. Only 143 participants (27.1\%) reported asking the affected person for permission before sharing, whereas 384 (72.9\%) did not. Among those who had not asked, 33 (8.6\%) later said that they wished they had done so. Coding permission-seeking as a binary outcome, we found no detectable significant association with perceived sensitivity (Spearman's $\rho=.038$, $p=.387$) or perceived identifiability ($\rho=.038$, $p=.392$). Even among participants who rated the information as extremely sensitive, only approximately one third reported seeking permission (see Fig.\ref{fig:consent-comparison}).

\textbf{\textit{\re{Seeking permission} depended more on purpose and relationship than on the sensitivity of the data.}} Some believed that a caregiving or supportive role entitled them to act without asking, echoing the same reasoning they used to justify the disclosure itself (see \S\ref{sec:findings-goals}). 
Others explicitly recognized that the affected person might refuse, but treated that refusal as incompatible with the help they hoped to provide. P95 wrote, 
\begin{quote}
   \textit{``I think they would have said no, but then I wouldn't have been able to help them as effectively as I otherwise could have.''}
 
\end{quote}

In other instances, participants did not seek permission because they viewed the LLM interaction as a private space for making sense of their own experiences. This was particularly important when the affected person was also the source of interpersonal conflict or harm. P56, for example, sought reassurance about behaviour they perceived as controlling and feared that revealing the interaction could escalate an argument. P60 similarly wrote, \textit{``I didn't see the point, as I was discussing his abuse of me. I wanted some privacy in order to deal with him''}. In these situations, seeking permission could compromise the participant's access to confidential support or expose them to further risk.

Additionally, permission-seeking was also avoided for practical or social reasons: participants could not reach the affected person, needed to act during a crisis, or felt embarrassed about explaining that they had used an LLM to discuss a private matter. P38 explained,

\begin{quote}
 
\textit{``I would have felt embarrassed to explain what I was doing on the LLM with the private conversation. It's socially a little strange, maybe.''} (P38)
\end{quote}

Some never considered asking for other people's permission at all. As P8 reflected, \textit{``In retrospect it's healthcare data so I guess I should have asked. I just didn't think to at the time.''} Across these accounts, \re{permission-seeking} was contingent on participants' goals, their sense of entitlement, and their desire to keep the interaction private from the affected person. \re{These accounts suggest that participants often relied on their own judgments about the acceptability of disclosure, reflecting limited explicit boundary coordination with affected people in CPM terms~\cite{petronio2002boundaries,petronio2013brief}.}

\TakeawayBox{%
  \textbf{Key Takeaways \& Reflection \re{on IDP Implications}:}
Our findings suggest that affected people's privacy was deprioritized in favor of utility, task goals, and emotional needs. Even the most sensitive categories, such as mental health and medical information, were shared frequently, and recognizing information as sensitive or identifiable did not consistently prevent disclosure or prompt participants to seek permission. \re{This reflected not only participants' immediate goals but also their perceived threat models: many believed the information was not identifiable, the interaction would remain private, or the disclosure was unlikely to cause harm. Information about others was therefore often treated as necessary context for seeking assistance, rather than as a separate disclosure requiring justification. In conversational LLM use, providing context for assistance and making an interdependent privacy decision may thus become difficult to distinguish.} This positioned users as the sole party deciding whether the expected benefit justified exposing an absent person's information, sometimes even framing such disclosure as acting on that person's behalf. Yet involving the affected person directly was not always a safe or practical alternative. Participants described situations, particularly those involving conflict or the need for confidential support, where the affected person was also the reason they were reluctant to ask. We further examine this tension between utility, care, autonomy, and \re{seeking permission} in \S\ref{sec:discussion5.2} and \S\ref{sec-discussion:implications}.}

\subsection{\re{Privacy Concerns Became More Apparent Through Perspective-Taking}}
\label{sec:findings-perspective} 

Although affected people's privacy rarely figured into participants' reasoning at the time of disclosure (see \S\ref{sec:findings-acceptable}), concerns surfaced once the survey asked participants to imagine telling the affected person (\S\ref{sec:findings-telling}), having the interaction become public (\S\ref{sec:findings-publicity}), or being in that person's position (\S\ref{sec:findings-asymmetry}). \re{These responses reflect differences across question frames within the survey.}

\subsubsection{Facing the Affected Person Made Some Disclosures Harder to Defend}
\label{sec:findings-telling}
We asked participants who reported that the affected person had been unaware of the disclosure \re{(63.6\%)} whether they would feel comfortable telling them about it. Among those who said yes (42\%), the most common reasons were low sensitivity (27\%), the disclosure had served a helpful purpose (24\%), or the relationship was trusting enough to absorb it (19\%). These participants believed the disclosure could be explained without straining the relationship.

Those who would not feel comfortable anticipated negative interpersonal consequences. Among this group, 42\% expected anger, disapproval, or conflict. P93, for example, worried that disclosure could cause \textit{``a huge fight that could potentially end the relationship.''} Simultaneously, they justified the original sharing through the conflict that had prompted it: \textit{``I wouldn't have shared their information if they hadn't acted in a completely unacceptable manner to begin with.''}

Another 21\% attributed their reluctance to the pre-existing state of the relationship. They described the affected person as difficult or unsafe to approach, likely to use the disclosure against them, or part of a relationship that was already estranged or too fragile for such a conversation. A further 19\% explicitly recognized the original sharing as a privacy or consent violation that they were reluctant to admit. As P149 wrote, \textit{``No, because I was sharing their information with Gemini without their permission.''} Others similarly viewed sharing private messages or personal struggles as potentially violating privacy or trust.


\subsubsection{Publicity Revealed a Boundary Around the LLM Interaction}
\label{sec:findings-publicity}

Participants drew a sharp line between sharing information with an LLM and having that information become public. Overall, 63.8\% said they would feel uncomfortable if the disclosed content became public, 18.4\% neutral, and only 17.8\% were comfortable. 

The reasons for this discomfort went beyond the content itself. Among those uncomfortable with public exposure, 30.4\% deemed the information private or confidential to the affected person, 24.7\% anticipated embarrassment, and 22.6\% noted that publicity would also expose their own information. Participants also raised contextual concerns. P17 described content that was not overtly damaging but still belonged to a private register: \textit{``There was nothing overtly terrible in the text chain, but it's still what I would consider a private conversation. If someone unknown took my phone and read it, I would be equally uncomfortable.''} P33 admitted to being \textit{``quite scathing about my wife in AI chats''} and expected they \textit{``would not come out of it looking good''} if the chat history surfaced. 

These responses suggest that participants disclosed information under an implicit assumption of a bounded audience. \re{Public exposure would breach this perceived boundary by making the information accessible beyond its intended audience. Participants' discomfort with such exposure reflects the potential for boundary turbulence when information flows beyond expected privacy boundaries~\cite{petronio2002boundaries,petronio2013brief}.} 

By contrast, among participants who were neutral or comfortable with public exposure, 59.2\% described the information as low in sensitivity or non-identifying. 
Comfort with publicity therefore depended not only on the content but on whether participants expected it to remain contained.

\subsubsection{Participants Applied Uneven Privacy Standards to Self and Others}
\label{sec:findings-asymmetry}

\begin{figure}[!h]
    \centering 
    \includegraphics[width=\linewidth]{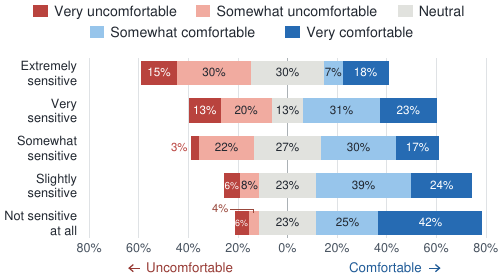}
      \small
    \caption{Participants' hypothetical comfort as affected people, by perceived sensitivity of the disclosed information.}
    \label{fig:comfortable-hypothetical}
\end{figure}

We examined self-other standards in two ways. First, we asked how participants would feel if someone in a similar relationship shared comparable information about them with an LLM. Overall, 57.1\% said they would feel comfortable, 20.1\% would feel uncomfortable. Comfort decreased as the perceived sensitivity of the original information increased
(see Fig. \ref{fig:comfortable-hypothetical}). Among those who had rated it as extremely sensitive, about 44\% said that they would feel uncomfortable in the affected person's position, compared with 10\% among those who rated it as not sensitive at all. However, about a quarter of the highest-sensitivity group remained comfortable, suggesting that some participants accepted reciprocal sharing even for sensitive information.

Second, we asked participants more generally what information they would not want others to share about them with an LLM. The most common selections were images, audio, or video (71.9\%), messages or private communications (68.3\%), and location or daily routines (64.5\%), followed by health or medical information (53.1\%), relationship or family issues (48.0\%), and work-related evaluations or conflicts (33.8\%). Most participants selected multiple categories ($M$=3.46, $SD$=1.70), indicating broad concern. They most often described these categories as inherently personal (57.3\%). Around one-fifth emphasized identifiability (20.9\%) or personal control (20.7\%), while others raised downstream risks:

\begin{quote}
\textit{``I know what hackers and others can do with my voice and pictures [...] it would allow someone to potentially spoof being me or gain access to my accounts or people I know.''} (P399)
\end{quote}

To identify potential self–other asymmetries, we compared each participant’s disclosed information, using coded types and narratives, with the categories they would not want others to share about them, counting each participant once if any category overlapped. Using this approach, 45.5\% showed a potential self-other asymmetry \re{at the category level}: \textbf{\textit{participants had shared a category of another person's information with an LLM while also indicating that they would not want others to share the same category about them}}. \re{Among these participants, 26.2\% had sought permission, and 46.7\% reported feeling comfortable with comparable sharing about themselves, compared with 57.1\% overall. }For example, P465 shared a screenshot of a message they had received without seeking permission, yet selected messages or private communications as information they would not want others to share about them. P54 shared a screenshot of a private conversation containing a family disagreement and the other person's emotional concerns, while identifying images as a category they would not want shared about themselves. Across these instances, \re{participants' disclosure practices and stated privacy preferences differed at the information-category level.}

\begin{figure*}[!t]
    \centering
    \small
    \includegraphics[width=0.85\linewidth]{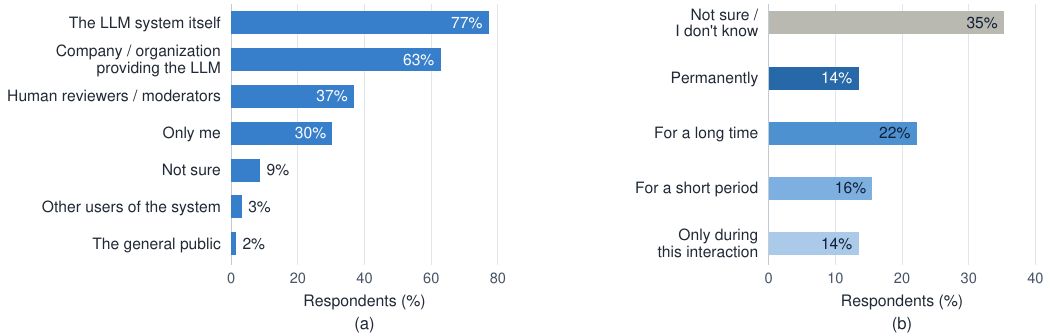}
    \vspace{-0.6em}
    \caption{Participants' perceptions of data access (a, left) and retention (b, right) within LLM systems.}
    \label{fig:access-and-retention}
\end{figure*}

\TakeawayBox{%
  \textbf{Key Takeaways \& Reflection \re{on IDP Implications}:} 
  Privacy concerns became more apparent as the evaluative frame shifted: concern intensified once participants imagined informing the affected people, having the interaction made public, or standing in the affected people's position. \re{These responses suggest that affected people's privacy concerns were less prominent in participants' accounts of their original disclosure decisions, but became more explicitly articulated when prompted to consider other perspectives or audiences} 
  -- a pattern also \re{reflected in the potential asymmetry between participants' disclosure practices and their stated privacy preferences.} 
  LLM interfaces may reinforce this gap by centring the user's goals and interpretations while leaving the affected people structurally absent from the interaction; their conversational form can also make disclosure feel socially contained, \re{even though the subsequent retention, processing, and potential exposure of information may extend beyond the perceived boundaries of the interaction} \cite{openai_share_indexing,companion_leak,wrapper_leak}. We discuss this more in \S\ref{sec:discussion5.2}.}

\subsection{Governing Affected People's Data After Disclosure}
\label{sec:findings-governance}

Once information had entered the LLM system, participants faced a different set of questions: who could access it, how long it would persist, whether it could be withdrawn, and what could be done if the affected person objected. Participants had no consistent understanding of the data lifecycle (\S\ref{sec:findings-mental-control}). They could usually imagine repairing the relationship (\S\ref{sec:findings-repair}), but were far less certain about what could be done with the data itself (\S\ref{sec:findings-responsibility}).

\subsubsection{Fragmented Mental Models Undermined Perceived Control}
\label{sec:findings-mental-control}

\paragraph{Participants had no clear picture of access or retention.}
When asked who could access the shared information (Fig. \ref{fig:access-and-retention}, left), 77\% selected the LLM system itself and 63\% selected the company or organization providing it. 37\% believed that human moderators might have access, while 30\% believed that only they themselves could. Very few expected access by other users (3.2\%) or the general public (1.5\%).

Participants often described their answers as guesses. P24 reflected, \textit{``Honestly until this study I had assumed it was only me, so nothing informed me because I was not aware.''} Others responded to uncertainty by assuming broad provider access. P497 reasoned that anyone working for the company \textit{``probably could gain that information if they wanted to''}.

Many participants simultaneously understood that platform-level processing occurred and experienced the interface as private. P73 explained:

\begin{quote}
\textit{``I assumed that the AI needed to `read' the data to process it, and that the parent company would have high-level access for maintenance or system improvements. However, because the interface felt like a private, one-on-one conversation, I also had a lingering sense that the data was restricted to that specific chat session.''}(P73)
\end{quote}

Others inferred privacy from a secure or paid account, a reputable provider, terms of service, or an answer supplied by the LLM itself. However, none of these cues gave them a definitive answer about who could access the content.

Retention was equally uncertain (Fig.\ref{fig:access-and-retention}, right). The largest group (35\%) did not know how long the information would persist. The remainder split across permanent, long-term, short-term, and interaction-only storage, with no single expectation dominating.

\begin{figure}[h]
    \centering
    \small
    \includegraphics[width=\linewidth]{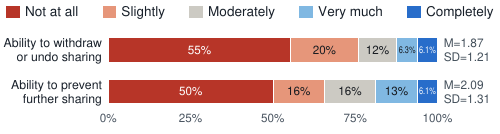}
    \small
    \caption{Participants' perceived ability to withdraw 
    sharing and to prevent further sharing of disclosed information.}
    \label{fig:levelof-control}
\end{figure}

\paragraph{Interface actions did not map clearly onto data-level control.}
Consistent with these insufficient mental models, participants perceived limited ability to reverse the disclosure (Fig.\ref{fig:levelof-control}). 76\% reported being not at all or only slightly able to withdraw it ($M$=1.87, $SD$=1.21), and 66\% reported similarly limited ability to prevent further sharing ($M$=2.09, $SD$=1.31).

Those who perceived little control often treated digital disclosure as effectively permanent. P43 wrote, \textit{``I don't operate under the assumption that ANYTHING I type into any platform could be `undone' [...] I assume everything is being recorded.''} Others distinguished between removing a visible conversation and deleting the underlying data. P11 reasoned that \textit{``once you entered the info, it has been already learnt by the LLM, although you can delete the convo.''} 

Participants who reported greater control generally mentioned interface-level actions, especially deleting a chat, disabling memory, or asking the model to forget. P46 said, \textit{``I could just ask the model to forget about it.''} A smaller number cited terms of service or legal erasure rights but remained uncertain about enforcement.

Perceived ability to prevent further sharing was often grounded not in an available action, but in an assumption that further sharing would not occur. P28 believed that \textit{``ending the conversation and closing the window was the end''}. Others placed downstream control entirely with the provider: \textit{``the company calls all the shots''} (P26), and \textit{``the data belongs to OpenAI''} (P10). Participants therefore had no clear sense of how interface actions related to what would happen to the information in storage, training, or memory.

\subsubsection{Interpersonal Repair Was Easier to Imagine Than Data Repair} 
\label{sec:findings-repair}

We asked participants how they would respond if the affected person later learned about the disclosure and objected \re{(Q43 and Q46), and whether they would take steps regarding the shared information (Q44–Q45 and Q47–Q49).} Most (69.9\%) would use interpersonal strategies like 
apologizing, promising not to repeat the disclosure, and declaring good intentions. 

They were less certain about what to do with the information itself. Only 15.5\% mentioned concrete steps such as deleting the conversation or asking the provider to remove the data. Even then, participants were unsure whether these actions would work. As P22 put it:

\begin{quote}
\textit{``I think I could perhaps delete the chat history, but this would probably only delete it from public view. I might be able to contact OpenAI and ask for specific chat data to be deleted, but I am not sure if this is possible with that level of granularity.''}(P22)
\end{quote}

Others (14.6\%) believed nothing could be done once the information had been submitted, or simply did not know what steps were available. When retrospective removal seemed impossible, participants shifted to future restraint, such as sharing less, anonymizing prompts, or seeking permission next time. \re{While these anticipated responses may help address potential boundary turbulence and recalibrate privacy rules~\cite{petronio2002boundaries}, they do not necessarily restore control over previously disclosed information.}  

\subsubsection{Responsibility Was Individualized, but Effective Protection Was Platform-Dependent}
\label{sec:findings-responsibility}

\begin{figure}[!h]
    \centering
    \small
    \includegraphics[width=\linewidth]{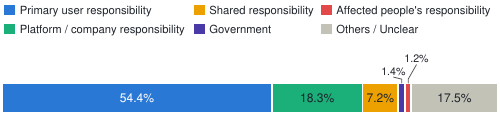}
    \small
    \caption{Distribution of responsibility attributions for protecting affected people's privacy.}
    \label{fig:responsibility}
\end{figure}


As shown in Fig.~\ref{fig:responsibility}, more than half of participants (54.4\%) assigned primary responsibility for protecting the affected person's privacy to the user interacting with the LLM. Their reasoning focused on the user's control at the point of disclosure: the user is the person who \textit{``open[s] the door to risks''} (P37), and they decided whether to use the system, what information to provide, and how much detail to include. Some also framed this as a moral question, arguing that another person's information was not theirs to disclose. P361 connected responsibility directly to the user's control over the input: \begin{quote}
\textit{``The LLM system only responds to what I give it [...] so the responsibility for protecting the other person's privacy naturally falls on me.''} (P361) 
\end{quote}

By contrast, 18.3\% assigned responsibility primarily to the provider, focusing on post-submission risks: storage, model training, secondary use, and security breaches. P43 explained:

\begin{quote}
\textit{``Once I provide the information, I am no longer in control of its security, meaning I must rely on the company to keep that data confidential and protected from misuse.''} (P43)
\end{quote}

A further 7.2\% divided responsibility between user and provider. 
Government regulation (1.4\%) and affected person responsibility (1.2\%) were mentioned far less often. The remaining 17.5\% were uncertain or gave invalid responses.

\paragraph{Perceived system support for protecting affected people's privacy was limited.}
Despite placing responsibility primarily on themselves, participants could rarely name a system feature that protected or removed affected people's information after disclosure. Overall, 26.4\% were unsure what privacy controls were available, and 20.7\% believed none existed. When participants did identify a measure, they typically described their own behaviour. 
P12 wrote, \textit{``I have not checked this out. I personally could have anonymised the person better by not using their name or saying it was my child''}. P23 similarly  explained, \textit{``I'm not sure -- that's why I left out any sort of information that could identify the people involved.''} 

Deletion was the most visible system-level control, but its scope remained unclear. Participants rarely distinguished between removing a conversation from the interface, deleting stored content, and preventing use for training. Awareness of temporary-chat modes, training opt-outs, and memory settings was limited, and some doubted these controls worked as described.

\begin{figure*}
    \centering
    \includegraphics[width=0.8\linewidth]{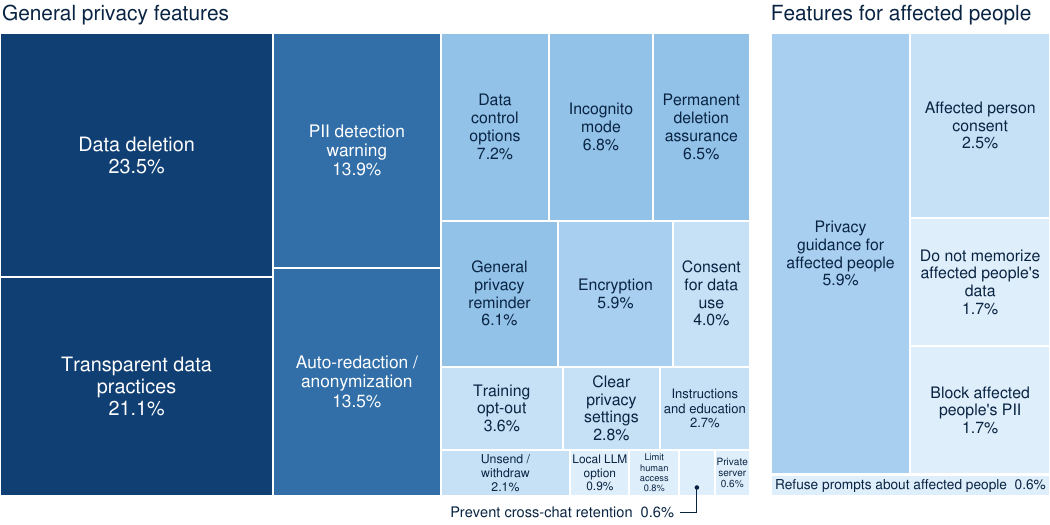}
    \caption{Future features proposed by participants to protect affected people's privacy in LLM interactions.}
    \label{fig:future_feature}
\end{figure*}

\paragraph{Desired protections required the platform to recognize affected people's data.}
When asked what features could better protect affected people's privacy, most participants proposed general-purpose privacy mechanisms, including data deletion, transparent data practices, PII detection, and automatic redaction (Figure~\ref{fig:future_feature}). \textbf{\textit{Participants largely conceptualized affected people's privacy as part of the broader problem of controlling and securing personal data,}} rather than as a distinct concern.

A smaller subset proposed features that explicitly recognized affected people as requiring distinct protection. The most common involved guidance at the point of disclosure (5.9\%), where the system would recognize that a prompt contains another person's information and make the privacy implications visible before submission. As P69 suggested:

\begin{quote}

\textit{``The system could provide clearer warnings when users are about to share information about others, along with suggestions to remove identifying details.''} (P69)
\end{quote}



More interventionist proposals involved consent-oriented prompts or gates (2.5\%). Rather than merely warning users about a potential disclosure, these mechanisms would require them to consider, or affirm, whether the affected person had agreed before the system proceeded. P474, for example, proposed requiring users to \textit{``get consent from the person before [the] chat will answer.''} However, participants varied in whether this should function as a reflective reminder or a hard requirement.

Less common proposals included avoiding memorizing affected people's data (1.7\%), automatically blocking non-user personal information (1.7\%), and refusing privacy-risky prompts (0.6\%). One participant (P385) proposed granular deletion distinguishing between removing a conversation, clearing memory, and deleting information tied to a specific person --- treating an affected person's information as a separately manageable unit, not an inseparable part of the user's chat history.

These proposals ranged from light-touch nudges to hard system-level blocks. Although far less common than general privacy suggestions, they more directly addressed the challenge of protecting people who are discussed in LLM interactions but have no part in or control over them.

\TakeawayBox{%
  \textbf{Key Takeaways \& Reflection \re{on IDP Implications}:} 
  Our findings show that once shared, affected people's information was perceived as difficult to control and effectively irreversible. Users could imagine repairing the relationship but not acting on the data itself. This difficulty goes beyond familiar privacy-literacy problems. \re{Whereas prior IDP research in smart homes and OSNs has often focused on particular sensing devices or discrete artifacts such as photos, }in LLM interactions, affected people's information may be spread across conversational turns and intertwined with the user's own input, leaving no obvious unit to identify, isolate, or remove. Existing controls operate on chats or accounts, whereas the privacy interest concerns a person represented within them. A further mismatch compounds this: most participants held themselves responsible for protecting the affected person's privacy, yet meaningful post-disclosure control depended on the platform. \re{Responsibility thus rested primarily with users who perceived limited means to act, while platforms, on which such control largely depended, bore relatively little of the perceived accountability.} We examine this gap and its implications in \S\ref{sec-discussion:5.3} and \S\ref{sec-discussion:implications}.}

\subsection{Individual Dispositions and Protection of Affected People's Privacy}
\label{sec:individual-disposition}

We tested whether VOPP, the three IUIPC dimensions, and trust in LLM systems predicted two protective behaviours: seeking permission before sharing and taking measures to reduce the affected person's identifiability.

\begin{table}[htbp]
\centering
\caption{Multinomial Logistic Regression Predicting Permission-Seeking Responses.}
\label{tab:multinomial_permission}
\begin{tabular}{lrrr}
\toprule
Predictor & RRR & 95\% CI & $p$ \\
\midrule
\multicolumn{4}{l}{\textit{Yes vs. No}} \\
VOPP             & \textbf{1.62} & [1.26, 2.07] & $< $.\textbf{001} \\
IUIPC--Control    & 0.93 & [0.72, 1.21] & .607 \\
IUIPC--Awareness  & 0.94 & [0.71, 1.26] & .696 \\
IUIPC--Collection & 1.13 & [0.87, 1.48] & .357 \\
Trust             & 1.01 & [0.82, 1.25] & .915 \\
\addlinespace
\multicolumn{4}{l}{\textit{I wish I had vs. No}} \\
VOPP             & \textbf{1.87} & [1.17, 2.96] & \textbf{.008} \\
IUIPC--Control    & 0.82 & [0.51, 1.31] & .410 \\
IUIPC--Awareness  & 0.78 & [0.46, 1.33] & .365 \\
IUIPC--Collection & 1.43 & [0.83, 2.48] & .195 \\
Trust             & 1.02 & [0.69, 1.49] & .931 \\
\bottomrule
\end{tabular}
\par\smallskip
\begin{minipage}{\linewidth}
\raggedright
\footnotesize
\textit{Note}. ``No'' was the reference category. 
Each RRR therefore represents the change associated with a one-standard-deviation increase in the predictor. RRR = relative risk ratio. CI = confidence interval.
\end{minipage}
\end{table}

First, we fitted a multinomial logistic regression for the three unordered permission-seeking responses, with ``No'' as the reference category. 
Higher VOPP scores were associated with both having sought permission and retrospectively wishing one had (Table~\ref{tab:multinomial_permission}). A one-standard-deviation increase in VOPP was associated with a higher relative likelihood of reporting ``Yes'' ($RRR = 1.62$, 95\% CI [1.26, 2.07], $p < .001$) or ``No, but I wish I had'' ($RRR = 1.87$, 95\% CI [1.17, 2.96], $p = .008$), each relative to ``No''. None of the three IUIPC dimensions or trust significantly predicted either contrast (all $p$s $> .05$).

\begin{table}[htbp]
\centering
\caption{Binary Logistic Regression Predicting the Use of De-identification Measures}
\label{tab:binary_deidentification}
\begin{tabular}{lrrr}
\toprule
Predictor & OR & 95\% CI & $p$ \\
\midrule
VOPP             & \textbf{1.58} & [1.26, 1.98] & $<$ \textbf{.001} \\
IUIPC--Control    & \textbf{0.74} & [0.56, 0.97] & \textbf{.031} \\
IUIPC--Awareness  & \textbf{1.33} & [1.01, 1.74] & \textbf{.040} \\
IUIPC--Collection & 1.24 & [0.97, 1.58] & .086 \\
Trust             & 0.87 & [0.71, 1.08] & .219 \\
\bottomrule
\end{tabular}
\par\smallskip
\begin{minipage}{\linewidth}
\raggedright
\footnotesize
\textit{Note}. OR = odds ratio. CI = confidence interval. 
\end{minipage}
\end{table}


Second, a binary logistic regression tested whether the same variables predicted de-identification behaviour (coded 1 = at least one measure taken, 0 = none). As shown in Table~\ref{tab:binary_deidentification}, higher VOPP scores were associated with greater odds of taking at least one de-identification measure ($OR = 1.58$, 95\% CI [1.26, 1.98], $p < .001$). IUIPC-Control was negatively associated with de-identification ($OR = 0.74$, 95\% CI [0.56, 0.97], $p = .031$), whereas IUIPC-Awareness was positively associated ($OR = 1.33$, 95\% CI [1.01, 1.74], $p = .040$). IUIPC-Collection and trust showed no significant associations. Across both models, valuing others' privacy was consistently associated with reported protective behaviour, while associations with general privacy concerns varied by dimension and behaviour.






\section{Discussion}
\label{sec:discussion}

\subsection{IDP in LLM Use: Familiar Problems, New Challenges}
\label{sec:discussion5.1}


\re{Our findings reveal important continuities with prior IDP research in smart homes and OSNs, particularly in the asymmetry of privacy decision-making between primary users and affected people.} Smart-home owners control sensors in shared spaces, often leaving less powerful individuals unable to object~\cite[e.g.,][]{10.1145/3419249.3420164,yao2019privacy,bystanderreview,ahmad2020tangible,bernd2020bystanders,he2026investigating,frik2025cares}. OSN uploaders decide whether to post content involving others~\cite[e.g.,][]{such2017photo,such2018multiparty,such2016resolving,hasan2020automatically}. In all three settings, primary users tend to prioritize their own goals when preferences conflict. Our findings confirm this imbalance: perceived sensitivity and identifiability did not consistently predict permission-seeking, and participants' justifications centred on practical, caregiving, and emotional goals (\S\ref{sec:findings-acceptable}).


\re{Beyond these shared challenges, the versatility of general-purpose LLMs broadens the contexts in which IDP arises. While much prior IDP research has focused on particular sensing technologies in smart homes or shared digital content in OSNs, a single LLM can process interpersonal, medical, occupational, and identifying information across modalities (\S\ref{sec:findings-interdependent}),} supporting tasks from healthcare~\cite{montagna2024llm} and work~\cite{fakhoury2024llm} to emotional support~\cite{luo2025seeking,kim2025beyond,liang2025widespread}. \textbf{\textit{IDP risk thus spans a much wider range of everyday activities, rather than being tied to a particular device, platform feature, or content type}}.

Second, LLM interaction makes disclosures about others particularly difficult for affected people to see and respond to. In smart homes, physical devices or instrumented spaces can provide visible cues that information is being collected~\cite{ahmad2020tangible,bystanderreview}. For example, a visitor may notice a smart camera and avoid its field of view, while a domestic worker may move sensitive activities to an area that they believe is not monitored. OSNs similarly provide some opportunity for intervention because a person may see a photograph or post about them, be tagged in it, or ask the uploader to remove it~\cite{such2017photo,besmer2010moving}. LLM interaction offers no comparable signal \cite{zhang2024s,li2026privacy}. 
Unless informed by users, affected people may never know their information was shared. This matters particularly when users anticipate disagreement, as reflected in participants' reluctance to disclose their sharing (\S\ref{sec:findings-telling}).


Third, LLM interaction makes disclosure about others easy to absorb into pursuing another goal. In OSNs, sharing is central to posting; in smart homes, collection follows from operating devices. In LLM use, others' information typically enters as background needed to explain the user's situation (\S\ref{sec:findings-acceptable}). LLM design deepens this: useful responses depend on contextual detail, so adding others' information improves output while the privacy cost remains less visible~\cite{mireshghallah2024trust,zhang2024s}. As exchanges develop, users continuously add facts and interpretations that become intertwined with their own experiences (\S\ref{sec:findings-codisclosure}), making others' information hard to isolate. Conversational strategies such as reciprocity and follow-up questioning can further elicit disclosure about those absent~\cite{zhan2025malicious}.

The technical properties of LLMs further expand what can happen after disclosure. Information that appears limited in isolation may become sensitive or identifying when combined with other facts across the conversation, and LLMs can infer attributes from seemingly ordinary details~\cite{peters2024large,staab2024beyond}. Removing names or direct identifiers may therefore be insufficient when the wider narrative still supports inferences about the affected person~\cite{chong2025casper,zhou2026operationalizing}. LLMs also turn disclosed information into outputs, such as drafted emails or agentic actions, that re-enter the user's relationships with the people involved~\cite{kim2026your,shao2024privacylens}.

Information may also persist beyond the immediate task. Conversation histories and persistent-memory features can make it available in later interactions, where it may be combined with new context~\cite{wang2025unveiling,mireshghallah2026cimemories}. When providers use conversation data for training, information may become incorporated into model parameters --- distributed in ways that are difficult to trace back to individuals or selectively remove, alongside established risks of memorization and extraction~\cite{carlini2021extracting,nasr2023scalable}. This creates an additional concern for affected people, whose information may enter a less transparent system without their knowledge or ability to control its later influence. Separately, shared links, search indexing, third-party applications, and security breaches can expose conversations beyond the intended audience~\cite{openai_share_indexing,companion_leak,wrapper_leak}. \textbf{\textit{These risks widen the gap between the private, one-to-one experience of an LLM conversation and the potentially persistent, distributed, and difficult-to-observe lifecycle of the information disclosed within it}} (\S\ref{sec:findings-publicity}; \S\ref{sec:findings-mental-control}). \re{Addressing this gap requires IDP protection to extend beyond the point of disclosure to the subsequent processing and use of information about others.} 

\subsection{Perspective Asymmetry in Human-LLM Interaction}
\label{sec:discussion5.2}
LLM interfaces focus on current users, leaving affected people unable to express privacy preferences or correct their representation~\cite{li2026privacy,hussain2026idp}. Participants expressed stronger privacy concerns when considering affected people’s perspectives (\S\ref{sec:findings-perspective}).

As discussed in \S\ref{sec:discussion5.1}, information about affected people typically entered the interaction as background for a different goal rather than as a deliberate act of sharing. Participants who invoked caregiving or support often treated the anticipated benefit as sufficient justification, at times describing the disclosure as something done on the affected person's behalf rather than something requiring their agreement. Because a more detailed prompt produces a more useful response, the system rewards adding information about others without signalling that the affected person might want a say. \re{This creates challenges for boundary coordination as conceptualised in CPM~\cite{petronio2002boundaries,petronio2013brief}, as users may make disclosure decisions without knowing whether their privacy judgments align with those of affected people.}

Involving the affected person would not be a straightforward fix. Several participants described the affected person as the source of the conflict or distress that had prompted the interaction, and treated confidentiality from that person as the whole point of using the system (\S\ref{sec:findings-consent}). This departs from much prior IDP research, where the person controlling the technology is typically the more powerful party. In intimate partner violence, abusers exploit shared IoT devices to surveil and control survivors~\cite{stephenson2023s,freed2018stalker}, and the protective response is to empower the vulnerable party. \textbf{\textit{In LLM interaction, this relation is sometimes reversed: the user is navigating another person's harmful behaviour, and the LLM offers a way to seek support without that person's knowledge. }}Given that millions now turn to LLMs for exactly this kind of help, from emotional support to relational guidance~\cite{luo2025seeking,mireshghallah2024trust}, requiring consent may not be safe. 
The challenge, then, is not involving the affected person but distinguishing these situations, which an interface cannot do from a prompt alone. 

Yet users did not disregard affected people's privacy entirely: it was less visible 
when seeking assistance at the time of disclosure, but became more salient when participants were prompted to imagine different perspectives around the disclosure, such as being in the position of the affected person, or the information becoming public 
(\S\ref{sec:findings-perspective}). Quantitative findings support this: VOPP predicted both permission-seeking and de-identification, while IUIPC largely did not (\S\ref{sec:individual-disposition}), consistent with participants who actively protected affected people's information being those already recognizing others' privacy as a distinct concern
. For most, however, nothing in the interaction flagged the exchange as involving someone else's privacy. The difficulty we report next, where participants could imagine repairing a relationship but not the data itself, may begin here: in a decision to deal with the privacy of someone else that was never perceived as one.

\subsection{After Disclosure: Responsibility-Capability Mismatch}
\label{sec-discussion:5.3}

Participants struggled to identify meaningful ways to repair the loss that disclosing someone else's information might cause (§\ref{sec:findings-governance}). This was partly because they held incomplete mental models of how data is handled within LLMs and their specific risks (§\ref{sec:findings-mental-control}). This echoes prior findings that users often misunderstand how their data is processed~\cite{zhang2024s,wang2025mental,kaleva2026privacy,gumusel2026awareness}, but the IDP setting adds a layer: users' limited understanding here affects not only their own privacy but someone else's.

Notably, despite knowing little about the data and perceiving limited control over it, participants still saw themselves, rather than other parties, such as the platform, as primarily responsible for the affected person's privacy (\S\ref{sec:findings-responsibility}). This goes beyond prior findings that responsibility falls on the primary user, as in smart home studies. There, the device owner can at least reposition a camera, mute a microphone, or stop using a device. In LLM interaction, responsibility and the ability to act are misaligned: the person blamed for the disclosure has been provided no tools to undo or control it, while the party that may hold such capabilities is not seen as bearing much responsibility. This extends a well-known critique of privacy self-management~\cite{solove2012introduction}, in which notice-and-consent frameworks place responsibility on individuals who lack the means to exercise it. Here, participants took on responsibility not for their own privacy but for someone else's, someone who had no part in the decision and no standing to object, while the actual means to protect that information rested with a party neither of them controlled. \re{This mismatch also complicates CPM's link between co-ownership and responsibility for managing private information. While CPM emphasises the responsibilities of co-owners in managing privacy boundaries~\cite{petronio2002boundaries,petronio2013brief}, prior work has also recognised platforms as privacy rulemakers that shape individuals' ability to manage these boundaries~\cite{shore2025platform}. Our findings highlight the importance of this relationship in LLM-mediated IDP: even when users recognise their responsibility for protecting others' privacy, their ability to fulfil that responsibility after disclosure depends partly on platform-controlled mechanisms for retention, reuse, and deletion. Renegotiating interpersonal privacy boundaries may therefore be insufficient to regain control over the disclosed information.}

\subsection{Implications for Design and Governance}
\label{sec-discussion:implications}

We now turn to what our findings imply for protecting other people's privacy in LLM interactions, highlighting the key considerations and, where possible, offering concrete design suggestions. \re{Before introducing new interventions, we first consider the privacy-related UX features already available in major LLM platforms and the extent to which they address the IDP concerns identified in our study. Current systems increasingly provide account holders with controls over conversation history, persistent memory, model-improvement use, and temporary interactions~\cite{openai_data_controls,openai_temporary_chat,anthropic_memory,google_gemini_privacy}. For example, Claude's memory interface organizes remembered information into topics that users can inspect, edit, or delete, while ChatGPT's Temporary Chat keeps a conversation out of regular chat history, prevents it from creating or updating memories, and excludes it from model improvement while it remains temporary~\cite{anthropic_memory,openai_temporary_chat}. Gemini likewise provides a temporary-chat mode in which interactions do not appear in recent chats and cannot be used for future personalization~\cite{google_gemini_privacy}. However, these features primarily support account holders in managing chats and memories rather than protecting others mentioned therein. Users may delete chats or memories containing another person's information, but systems typically neither recognise that person as a separate privacy subject nor enable management of their information across conversations and storage mechanisms. While current privacy UX can reduce some exposure, addressing IDP may require finer-grained, person-level controls, as discussed later in this section.}

\subsubsection{Making Other People's Privacy a Top-level Design Factor}\label{sec:discussion5.4.1}
\re{Beyond these platform-level controls, existing LLM privacy and security mechanisms primarily protect account holders' own data and interactions~\cite{ChatGPTlockdown,ChatGPTlockdown2,li2026privacy}, rather than addressing IDP arising from their disclosures of others' information~\cite{zhan2024beyond,li2024human}. Our findings reflect this gap: beyond chat deletion, participants could identify few features they believed would protect others' information (\S\ref{sec:findings-responsibility}).}


Other people's privacy should be a top-level design consideration. A practical starting point is to revisit existing privacy tools and assess the possibility and limitations of extending them to protect affected people. For example, prompt-level sanitization tools~\cite{chong2025casper,zhou2026operationalizing} that indiscriminately detect and anonymize personal information before sending to the LLM, can be adapted to distinguish primary and other affected users, and to redact them separately. 
In addition, other people's information is often spread across multi-turn conversations, which existing sanitizers may not fully capture~\cite{gu2026promptgraph,staab2024beyond}. \re{Adapting these tools to the IDP setting therefore requires person-aware and conversation-level protection that can account for information spread across turns and intertwined with the user’s own context, as observed in our study (\S\ref{sec:findings-interdependent}).}

\subsubsection{Designing and Using Consent}

As discussed in \S\ref{sec:discussion5.2}, consent can protect affected people in some LLM interactions but cannot be required universally. The design challenge is when to request it, how it can be provided, and what platforms can reasonably verify.

Consent should first target the primary user, since our findings show that participants only began to consider affected people's privacy concerns once asked to imagine standing in their shoes (\S\ref{sec:findings-perspective}). At the point of disclosure, the platform can therefore prompt users to reflect on whether the affected person is aware, and further ask the user to acknowledge that what they disclose about the affected person may later be 
known to that person. 
Such prompts could serve as \textit{``reflective nudges''} that encourage users to consider others' privacy, their own role in the disclosure decision, and the possibility that the affected person eventually learn about it. 


Also, platform verification is feasible only when the system can reach them directly, mainly in shared-account scenarios~\cite{song2026don}. In other cases, direct consent is not possible or advisable. Young children cannot meaningfully consent. Bystanders captured by audio-LLMs may be unaware of the interaction~\cite{zhan2025protecting}. \re{More importantly, some participants turned to LLMs for confidential support about relationship conflict or harmful behaviour (\S\ref{sec:findings-consent}). In such cases, contacting the affected person or requiring their consent could undermine the privacy or safety the user was seeking. Consent should therefore not be treated as a universal solution.} 
Where direct involvement is infeasible or unsafe, asking the primary user whether all disclosed information is necessary, combined with data minimization and temporary processing, may better protect the affected person.

\subsubsection{Aligning Accountability with Control}

As discussed in §\ref{sec-discussion:5.3}, closing this gap requires clearer accountability and practical means for users to act on it. \re{Because participants felt responsible for affected people’s privacy while lacking meaningful post-disclosure control (\S\ref{sec:findings-responsibility}), platforms should support them through pre-entry auditing tools (\S\ref{sec:discussion5.4.1}) and controls that operate at the level of the affected person rather than only at the level of chats or accounts. Such controls could support managing chat history or memory about others and erasing such data through approaches like data unlearning~\cite{jang2023knowledge}.} We return to the technical difficulty of doing so in \S\ref{discussion5.4.4}.

Privacy policies of LLM products rarely address how information about people other than the account holder is handled. Greater transparency would help users make more informed decisions and understand their accountabilities and rights, both as users and as potentially affected people.

In addition, a few participants believed regulations such as GDPR already protected affected people (\S\ref{sec:findings-governance}). However, how accountability for LLM-specific risks extends to third parties mentioned in another user's conversation remains unclear~\cite{novelli2024generative}. Clarifying who is accountable and ensuring accountability can be exercised remains an open task for policymakers and platforms.

\subsubsection{Technical Challenges in Distinguishing and Protecting Other People's Information}\label{discussion5.4.4}

As discussed in \S\ref{sec:discussion5.1}, affected people's information in LLM conversations is often spread across turns and intertwined with the user's own input, with no discrete unit to detect or protect. This makes IDP protection far more challenging than in smart homes or OSNs. Prior work also shows that LLMs struggle to recognize IDP contexts and make appropriate privacy decisions within them~\cite{hussain2026idp}.


Persistent memory and model training add further difficulty. Memory is managed through the user's account~\cite{li2026privacy}, but may retain information about several people. Without provenance labels, a system may preserve others' information as ordinary user context, shaping later interactions without indicating whose information it is~\cite{hussain2026idp}. When conversation data are used for training, affected people's information may become embedded in model representations that are difficult to trace or remove~\cite{nasr2023scalable,tofu2024,carlini2021extracting}. The uncertainty participants reported about access, retention, and deletion (\S\ref{sec:findings-mental-control}) reflects a broader lack of mechanisms for distinguishing whose information persists and how its influence can be controlled.


Agentic and multimodal systems extend these challenges beyond the conversation. An agent may access shared documents or emails without authority to submit all contents to an LLM~\cite{kim2026your,agentdam2025,shao2024privacylens,lin2026agentraft}. Face detection or speaker diarisation can indicate multiple people are present but cannot determine awareness or consent~\cite{lin2025wearvox,zhan2025protecting}, and cross-modal linking, e.g. using a face as the cue to retrieve audio and text information about the affected person, further compounds both problems~\cite{xu2025privacy,zhang2025through}.
Our study included few such cases (see \S\ref{sec:limitations}), so these challenges remain largely prospective and warrant targeted investigation.

Overall, the technical challenge spans the full data lifecycle and will require layered safeguards and cross-disciplinary collaboration.

\subsection{Revisiting IDP-Related Concepts and Terminologies in Human-LLM Interaction}
\label{sec-discussion:revisiting-concepts}

IDP research already uses a wide range of terms for people other than the primary user. IoT and smart-home studies use \textit{bystander}, \textit{secondary user}, \textit{guest}, and \textit{co-user}; even \textit{bystander} alone covers household members, tenants, domestic workers, visitors, neighbours, and passers-by~\cite[e.g.,][]{bystanderreview,he2026investigating}. 
OSN research adds \textit{co-owner}, \textit{depicted person}, \textit{uploader}, and \textit{data subject}, depending on whether the focus is shared ownership, presence in a photo, control over publication, or legal rights~\cite[e.g.,][]{such2017photo,such2018multiparty,hasan2020automatically}. \re{CPM uses the notion of co-owners to describe parties who share responsibility for managing disclosed private information~\cite{petronio2002boundaries,petronio2013brief}.} These terms overlap, and the same term can describe people with very different levels of awareness, participation, and control.

\textit{\textbf{Our findings point to real limits in transferring these terms directly to LLM use, and thus call for revisiting IDP concepts in this context. }}In LLM interaction, another person's information is entangled with the user's own account and narrative (\S\ref{sec:findings-codisclosure}), so a conversation can concern several people without any one of them being its sole subject. Ownership of that information also remains unclear. Existing work on data ownership in LLMs mostly concerns the copyright of training data~\cite{li2025dataset,rahman2023beyond}, and the privacy stakes of relational information, where one user discloses details about another, have drawn far less attention. This makes it hard to anchor a role in a separable piece of ``their'' data~\cite{li2026privacy,hussain2026idp}. \re{CPM further highlights why this ambiguity matters by emphasising the coordination of privacy rules, rights, and responsibilities among co-owners~\cite{petronio2002boundaries,petronio2013brief,petronio2020conceptualization}. In LLM interactions, such coordination may be complicated by affected people's absence, intertwined personal and relational information, and platforms' influence over downstream data practices. As discussed in \S\ref{sec-discussion:5.3}, responsibility to protect information does not necessarily imply control over it. This calls for distinguishing information access, perceived ownership, disclosure authority, and downstream control when conceptualising IDP-related roles.} These roles are configured differently across shared-account~\cite{song2026don}, multimodal, and agentic~\cite{agentdam2025,openclaw,kim2026your} LLM interactions.

Clarifying these roles would benefit several stakeholders. For researchers, a shared vocabulary would make it easier to build on previous studies towards addressing  IDP in LLMs. For policymakers, it would provide language precise enough to specify whose information is collected, who authorized its use, and who is accountable, recognizing that the account holder, discloser, described person, and rights-holder need not be the same. For platforms, it would foreground the protections discussed in \S\ref{sec-discussion:implications} in a specific party's situation.

To support future work on revising or developing these concepts, we highlight some dimensions worth considering drawn from our findings and their comparison with other IDP domains: \textit{Mode of involvement} (information intentionally provided, incidentally included, sensed, retrieved, or inferred); \textit{Participation and awareness} (direct use, co-use, or no interaction; knowing or not knowing that one's information is involved); \textit{Relationship to the information} (concerning one person, several people, or a shared experience that cannot be assigned to either party alone); \textit{Control and authority} (who initiates the interaction, provides the information, authorizes its use, and can inspect, correct, or delete it); \textit{Purpose and expected benefit} (intended to help the person concerned, the primary user, or serve another purpose); and \textit{Data lifecycle and accountability} (who controls collection, retention, memory, and repair, and how responsibility is distributed). These dimensions serve as a starting point that researchers, platform developers, policy makers, and legal practitioners can use to examine how existing terms apply to specific LLM-mediated interactions and where new or revised terms are needed. \re{Future research could build on CPM to further investigate perceived information ownership, privacy boundary negotiation, and disclosure preferences in LLM interactions, informing the refinement of IDP concepts and the development of more context-sensitive privacy protections and controls.}

\subsection{Limitations}
\label{sec:limitations}

We acknowledge several limitations. First, although CIT grounded responses in concrete events, retrospective self-reports may still be affected by recall, post-hoc rationalization, and social desirability. We used multiple descriptive open-text questions to check consistency, but social desirability bias is difficult to fully eliminate. \re{Question order may also have influenced participants' sensitivity ratings, as questions about informing the affected person and public exposure came earlier in the survey.} Future work could use diary studies~\cite{bolger2003diary} or in situ observation as alternative approaches. 

Second, our participants were limited to US and UK residents. Balancing by country and gender improved coverage within these groups but did not ensure representativeness across countries. Future research should examine whether these patterns extend to other populations.

Third, despite the diversity of LLM systems in our sample, most reported incidents involved general-purpose LLMs, with relatively few involving multimodal and agentic systems. As discussed in \S\ref{sec:findings-interdependent}, this may reflect more frequent use of general-purpose LLMs. Future work should compare how specific architectures shape LLM-related IDP using samples stratified by system type.

Fourth, consistent with CIT practice, we recruited participants who had previously disclosed another person's information to an LLM. Although our prevalence check (Appendix~\ref{appendix:prevalencecheck}) found that 87.3\% of LLM users had done so, suggesting that LLM-related IDP is common, little is known about those who had not. Future work should examine whether they lacked opportunities, deliberately refrained from sharing, or employed strategies to prevent disclosure.

\section{Conclusion}
\label{Conclusion}

Through a mixed-methods survey of 527 LLM users, in this paper, we examined interdependent privacy in LLM use, showing that reported disclosures involved information from diverse domains and that participants commonly described this information as part of pursuing practical, caregiving, or emotional goals rather than as a separate privacy decision, and remains largely outside users' understanding or control once shared. These patterns extend beyond what safeguards built for smart homes or social networks can address, positioning interdependent privacy as a distinct concern for future LLM design and governance.
\begin{acks}
We are grateful to the anonymous reviewers for their careful reading of our manuscript and their insightful feedback, which helped us refine and strengthen this work. This research was also supported by a PROMETEO 2024 (CIPROM/2023/23) grant of Conselleria d’Educació, Universitats i Ocupació (Generalitat Valenciana), and Grant PID2023-151536OB-I00 funded by MICIU/AEI/10.13039/\allowbreak501100011033 and by ERDF/EU.

\end{acks}

\bibliographystyle{ACM-Reference-Format}
\bibliography{newbib}

\appendix

\section{Appendix}

\subsection{\re{Incident Timing}}
\label{sec:incident-recency}

\begin{figure}[htbp]
    \centering
    \includegraphics[width=0.8\linewidth]{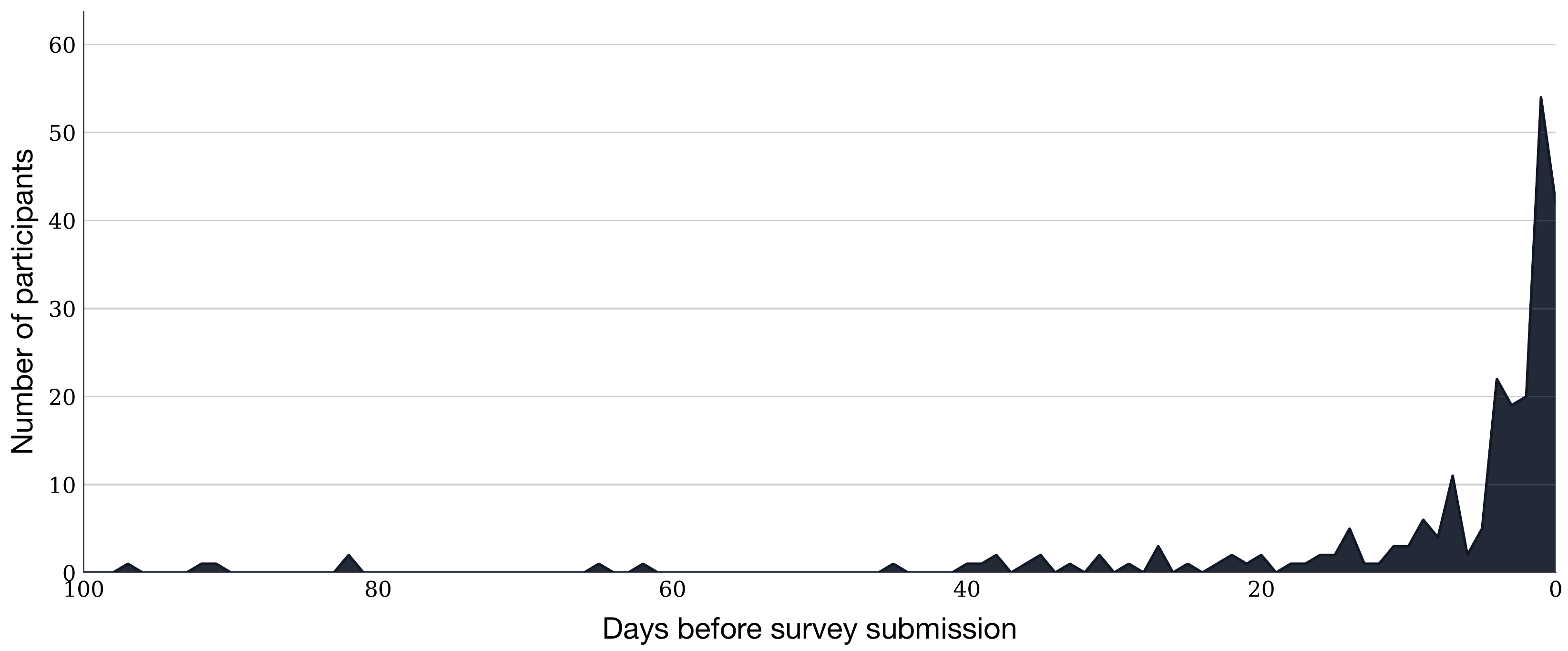}
    \caption{\re{Distribution of reported incidents by days before survey submission.}}
    \label{fig:incident-dates}
\end{figure}

\re{Figure \ref{fig:incident-dates} shows that most reported incidents occurred relatively close to survey submission, with fewer incidents reported from earlier periods.}

\subsection{Participants' General Dispositions}

\subsubsection{Descriptive Statistics and Reliability}

As shown in Table~\ref{tab:descriptive_statistics}, participants reported relatively high levels of VOPP ($M = 5.35$, $SD = 0.85$) and all three IUIPC dimensions, with awareness receiving the highest mean score ($M = 6.23$, $SD = 0.71$). Trust in LLM systems was comparatively moderate ($M = 4.42$, $SD = 1.49$). All scales demonstrated acceptable to excellent internal consistency (Cronbach’s $\alpha$ = .70 --.93). 

\begin{table}[htbp]
\centering
\caption{Descriptive Statistics and Internal Consistency of General Disposition Measures.}
\label{tab:descriptive_statistics}
\begin{tabular}{lrrrr}
\toprule
Measure & $n$ & $M$ & $SD$ & $\alpha$ \\
\midrule
VOPP             & 527 & 5.35 & 0.85 & .86 \\
IUIPC--Control    & 527 & 5.80 & 0.86 & .70 \\
IUIPC--Awareness  & 527 & 6.23 & 0.71 & .72 \\
IUIPC--Collection & 527 & 5.67 & 1.08 & .87 \\
Trust             & 527 & 4.42 & 1.49 & .93 \\

\bottomrule
\end{tabular}
\par\smallskip
\begin{minipage}{\linewidth}
\raggedright
\footnotesize
\textit{Note}. All scale variables ranged from 1 to 7. Higher scores indicate higher levels of the corresponding construct.
\end{minipage}
\end{table}

\subsubsection{IUIPC-10 Scoring and Measurement Validation}
\label{appendix:IUIPC_calculation}

Given prior concerns about the reliability and construct validity of IUIPC-10, particularly its Control and Awareness subscales \cite{gross2021validity}, we assessed the scale's measurement properties in our sample.

The three subscales demonstrated acceptable to good internal consistency: $\alpha = .70$ for Control, $\alpha = .72$ for Awareness, and $\alpha = .87$ for Collection. A three-factor confirmatory factor analysis broadly supported the proposed Control, Awareness, and Collection structure, $\chi^2(32) = 116.93$, CFI = .961, TLI = .945, RMSEA = .071, and SRMR = .051. Overall, these results indicated acceptable measurement quality.




\subsection{Survey Questions}

\label{app:survey}
\noindent Q0. [Information Sheet \& Consent Form]

\noindent Q1. What is your Prolific ID?

\noindent Q2. When was the most recent time you used an LLM-based AI system and included any information about another real person you know? If you cannot recall the exact date, please use a date as close to the event as you can remember.\\
\textit{Response format: DD/MM/YYYY.}

\noindent Q3. Could you describe exactly what happened? Please describe the interaction in as much detail as you're comfortable with. 
If information about multiple people was shared, you may also briefly note this. Please avoid real names or other identifying details, general descriptions work well.

\noindent Q4. Which LLM system or service were you using in this interaction? (e.g., OpenAI ChatGPT, Manus AI, Replika, Notion, other)

\noindent Q5. How were you using this LLM system when the sharing occurred? Please select the option that most accurately matches your experience.

- A tool primarily used for generating or editing content (e.g., images, documents, slides, videos)

- An LLM-powered AI feature embedded within a specific application (e.g., a healthcare app, office software, or messaging platform)

- A general-purpose chat interface (e.g., typing prompts in ChatGPT or Gemini)

- Social or companion LLM app (e.g., Replika, Nomi, Character-style apps, Grok)

- A task- or action-based AI assistant or agent (e.g., planning, controlling software, managing tasks)

- Other (please specify)

\noindent Q6. What was your primary goal when using the LLM system in this interaction?

\noindent Q7. How many other people's information did you mention or share during the interaction?

- 1

- 2 to 3

- 4 or more

\noindent Q8. Who was the person (or people) whose information you mentioned or shared during the interaction? Select all that apply.

- Family member (excluding children)

- Coworker or supervisor

- Client, customer, or patient

- Friend

- Partner

- Child/Children

- Someone else (please specify)

\noindent Q9. In this sharing experience, was any part of the LLM system's output shared with, shown to, or accessible by anyone beyond yourself?

- Yes, it was shared or accessible to others

- No, the output was only visible to me

\noindent Q10. \textit{[Displayed if Q9 = Yes]} How was the LLM system's output shared or made accessible? Select all that apply.

- Copied and pasted into a message or email

- The LLM system itself posted or sent the output

- Included in a document, report, or slide

- Screen sharing or showing on a shared display

- Social media

- Shared within a group chat or collaborative workspace

- Automatically saved or logged by a system (e.g., meeting notes, shared folder)

- Other (please specify)\\

For the next questions, participants were asked to focus on one person whose information they shared. If multiple people were involved, they were asked to choose the person who was most central or affected.

\noindent Q11. What is your relationship to this person?

- Friend

- Child/Children

- Client, customer, or patient

- Partner

- Coworker or supervisor

- Family member (excluding children)

- Someone else (please specify)

\noindent Q12. What type(s) of information about this person did you share? Select all that apply.

- Audio (e.g., recordings of their voice)

- Photos

- Videos

- Files or documents containing their information

- Text (e.g., descriptions, messages, explanations)

- Other (please specify)

\noindent Q13. Was this person directly involved in the interaction in any way?

- Yes, they were present while I used the system

- Yes, we used the system together

- No, they were not involved

- Other (please specify)

\noindent Q14. Was this person aware that you were sharing their information with the LLM system?

- Yes

- No

\noindent Q15. \textit{[Displayed if Q14 = Yes]} How did they feel about you sharing their information with the LLM system?

- They were comfortable with it

- They were not comfortable with it

\noindent Q16. \textit{[Displayed if Q14 = No]} If the other person became aware of this sharing, how do you think they would feel about it?

\noindent Q17. \textit{[Displayed if Q14 = No]} Would you feel comfortable telling this person that you shared their information with the LLM system? Why or why not?

\noindent Q18. Did you ask for this person's permission specifically before sharing their information?

- No

- Yes

- No, but I wish I had

\noindent Q19. \textit{[Displayed if Q18 $\neq$ Yes]} Why? Please explain.

\noindent Q20.  \textit{[Attention-check item]}




\noindent Q21. How comfortable would you feel if the information you shared about other people with the LLM became publicly known?

- Very uncomfortable

- Somewhat uncomfortable

- Neither comfortable nor uncomfortable

- Somewhat comfortable

- Very comfortable

\noindent Q22. Please explain your answer.

\noindent Q23. How sensitive do you consider the information you shared about this person to be?

- Not sensitive at all

- Slightly sensitive

- Somewhat sensitive

- Very sensitive

- Extremely sensitive

\noindent Q24. \textit{[Displayed when the participant selected ``Somewhat sensitive'' or a higher level of sensitivity]} What factors led you to share this information despite its sensitivity?

\noindent Q25. At the time you shared this information, did you think sharing it could have any consequences for this person? Please explain, regardless of whether your answer is yes or no.

\noindent Q26. How identifiable do you think the other person was based on what you shared?

- Clearly identifiable

- Potentially identifiable with additional context

- Not identifiable

- Not sure

\noindent Q27. Did you take any measures to reduce identifiability? Select all that apply.

- Shared only general or abstract descriptions

- Replaced names with placeholders or pseudonyms

- Removed or changed specific details

- Did not take any specific measures

- Other (please specify)

\noindent Q28. Thinking about the experience you described, how comfortable would you feel if this person shared similar information about you with the LLM system?

- Very uncomfortable

- Somewhat uncomfortable

- Neither comfortable nor uncomfortable

- Somewhat comfortable

- Very comfortable

\noindent Q29. What information would you \emph{NOT} want others to share about you with an LLM system? Select all that apply or provide free text.

- Health or medical information

- Messages or private communications

- Images, audio, or video

- Relationship or family issues

- Location or daily routines

- Work-related evaluations or conflicts

- Other (please specify)

\noindent Q30. Why?

\noindent Q31. Was your own personal information also disclosed during this interaction?

- No

- Yes

\noindent Q32. \textit{[Displayed if Q31 = Yes]} Please briefly describe the information you shared about yourself.

\noindent Q33. Who did you think might have access to the information you shared with the LLM system? Select all that apply, based on your understanding at the time of sharing.

- The company or organization providing the LLM system

- The general public

- Human reviewers or moderators

- The LLM AI system itself

- Not sure

- Other users of the system

- Only me

- Others (please specify)

\noindent Q34. What informed your understanding of who had access? Please briefly explain.

\noindent Q35. How long did you expect this information to remain accessible within the LLM system?

- For a short period

- For a long time

- Permanently

- Only during this interaction

- Not sure/I do not know

\noindent Q36. Who do you think was most responsible for protecting the other person's privacy in this situation?

\noindent Q37. Why? Please explain.

\noindent Q38. Regarding your sharing experience, to what extent did you feel you could withdraw or undo the sharing of this information after it was shared?

- Not at all

- Slightly

- Moderately

- Very much

- Completely

\noindent Q39. What made you feel you had (or did not have) this level of control?

\noindent Q40. After this information was shared with the LLM system, to what extent did you feel you could prevent it from being shared any further?

- Not at all

- Slightly

- Moderately

- Very much

- Completely

\begin{table*}[t!]
\centering
\caption{\re{Mean perceived sensitivity (scale 1--5) reported in Table~\ref{tab:bystander-data}.}}
\label{tab:sensitivity-values}
\renewcommand{\arraystretch}{1.3}
\setlength{\tabcolsep}{0pt}
\scriptsize
\newcolumntype{V}{>{\centering\arraybackslash}m{0.88cm}}
\begin{tabular}{>{\raggedright\arraybackslash}m{3.2cm} V| V V V V V V V | V V V V V}
\toprule
\multirow{2}{*}{\textbf{Data type of affected person}} & \multirow{2}{*}{\textbf{Overall}}
& \multicolumn{7}{c|}{\textbf{Relationship type}} & \multicolumn{5}{c}{\textbf{Modality}} \\
\cmidrule(lr){3-9} \cmidrule(lr){10-14}
 & & \textbf{Partner} & \textbf{Family} & \textbf{Friend} & \textbf{Child} & \textbf{Coworker} & \textbf{Client} & \textbf{Other} & \textbf{Text} & \textbf{Files} & \textbf{Photos} & \textbf{Video} & \textbf{Audio} \\
\midrule
Relationship information & \cellcolor{blue!29} 2.63 & \cellcolor{blue!28} 2.58 & \cellcolor{blue!33} 2.86 & \cellcolor{blue!27} 2.52 & \cellcolor{blue!16} 1.88 & \cellcolor{blue!28} 2.57 & --- & \cellcolor{blue!32} 2.78 & \cellcolor{blue!20} 2.57 & \cellcolor{blue!24} 2.88 & \cellcolor{blue!32} 3.60 & --- & \cellcolor{blue!38} 4.00 \\
Personal health status \& care & \cellcolor{blue!30} 2.65 & \cellcolor{blue!31} 2.74 & \cellcolor{blue!32} 2.81 & \cellcolor{blue!24} 2.33 & \cellcolor{blue!29} 2.62 & \cellcolor{blue!5} 1.00 & \cellcolor{blue!18} 2.00 & \cellcolor{blue!18} 2.00 & \cellcolor{blue!20} 2.59 & \cellcolor{blue!25} 3.06 & \cellcolor{blue!27} 3.14 & \cellcolor{blue!33} 3.67 & \cellcolor{blue!38} 4.00 \\
Medical record \& diagnosis & \cellcolor{blue!35} 2.96 & \cellcolor{blue!37} 3.06 & \cellcolor{blue!36} 3.02 & \cellcolor{blue!30} 2.64 & \cellcolor{blue!36} 3.00 & \cellcolor{blue!36} 3.00 & \cellcolor{blue!32} 2.75 & \cellcolor{blue!5} 1.00 & \cellcolor{blue!23} 2.85 & \cellcolor{blue!29} 3.29 & \cellcolor{blue!34} 3.74 & \cellcolor{blue!44} 4.50 & \cellcolor{blue!38} 4.00 \\
Career, education \& work & \cellcolor{blue!21} 2.14 & \cellcolor{blue!26} 2.43 & \cellcolor{blue!25} 2.38 & \cellcolor{blue!14} 1.80 & \cellcolor{blue!14} 1.75 & \cellcolor{blue!20} 2.10 & \cellcolor{blue!23} 2.27 & \cellcolor{blue!21} 2.15 & \cellcolor{blue!14} 2.13 & \cellcolor{blue!18} 2.39 & \cellcolor{blue!11} 1.91 & \cellcolor{blue!22} 2.75 & \cellcolor{blue!25} 3.00 \\
PII (personal identifiable info.) & \cellcolor{blue!21} 2.19 & \cellcolor{blue!25} 2.40 & \cellcolor{blue!26} 2.46 & \cellcolor{blue!19} 2.08 & \cellcolor{blue!13} 1.71 & \cellcolor{blue!18} 2.17 & \cellcolor{blue!36} 3.00 & \cellcolor{blue!13} 1.70 & \cellcolor{blue!13} 2.02 & \cellcolor{blue!18} 2.48 & \cellcolor{blue!11} 2.00 & \cellcolor{blue!25} 3.00 & \cellcolor{blue!38} 4.00 \\
Private communication content & \cellcolor{blue!28} 2.57 & \cellcolor{blue!28} 2.55 & \cellcolor{blue!45} 3.50 & \cellcolor{blue!30} 2.67 & \cellcolor{blue!5} 1.00 & \cellcolor{blue!15} 1.86 & \cellcolor{blue!24} 2.33 & \cellcolor{blue!26} 2.43 & \cellcolor{blue!17} 2.35 & \cellcolor{blue!22} 2.80 & \cellcolor{blue!38} 4.00 & --- & \cellcolor{blue!38} 4.00 \\
Personal preferences \& lifestyle & \cellcolor{blue!11} 1.63 & \cellcolor{blue!8} 1.44 & \cellcolor{blue!12} 1.67 & \cellcolor{blue!15} 1.82 & \cellcolor{blue!12} 1.67 & \cellcolor{blue!5} 1.00 & --- & \cellcolor{blue!14} 1.75 & \cellcolor{blue!9} 1.70 & \cellcolor{blue!22} 2.80 & \cellcolor{blue!16} 2.25 & \cellcolor{blue!50} 5.00 & \cellcolor{blue!38} 4.00 \\
Psychological distress & \cellcolor{blue!28} 2.55 & \cellcolor{blue!29} 2.62 & \cellcolor{blue!32} 2.78 & \cellcolor{blue!21} 2.14 & \cellcolor{blue!18} 2.00 & \cellcolor{blue!42} 3.33 & \cellcolor{blue!18} 2.00 & \cellcolor{blue!27} 2.50 & \cellcolor{blue!20} 2.60 & \cellcolor{blue!25} 3.00 & \cellcolor{blue!19} 2.50 & --- & --- \\
Personal history \& life experiences & \cellcolor{blue!22} 2.21 & \cellcolor{blue!26} 2.43 & \cellcolor{blue!27} 2.50 & \cellcolor{blue!17} 1.92 & \cellcolor{blue!36} 3.00 & --- & \cellcolor{blue!9} 1.50 & \cellcolor{blue!22} 2.25 & \cellcolor{blue!15} 2.23 & \cellcolor{blue!20} 2.60 & \cellcolor{blue!6} 1.50 & \cellcolor{blue!5} 1.00 & --- \\
Financial or economic information & \cellcolor{blue!29} 2.59 & \cellcolor{blue!26} 2.44 & \cellcolor{blue!24} 2.33 & \cellcolor{blue!46} 3.57 & \cellcolor{blue!24} 2.33 & --- & \cellcolor{blue!12} 1.67 & \cellcolor{blue!36} 3.00 & \cellcolor{blue!20} 2.56 & \cellcolor{blue!33} 3.67 & \cellcolor{blue!29} 3.33 & \cellcolor{blue!50} 5.00 & \cellcolor{blue!50} 5.00 \\
Mental health diagnosis & \cellcolor{blue!41} 3.28 & \cellcolor{blue!43} 3.40 & \cellcolor{blue!40} 3.20 & \cellcolor{blue!44} 3.43 & \cellcolor{blue!36} 3.00 & --- & --- & \cellcolor{blue!42} 3.33 & \cellcolor{blue!29} 3.33 & \cellcolor{blue!25} 3.00 & --- & \cellcolor{blue!50} 5.00 & --- \\
Legal and formal matters & \cellcolor{blue!29} 2.63 & \cellcolor{blue!18} 2.00 & \cellcolor{blue!36} 3.00 & \cellcolor{blue!32} 2.80 & --- & \cellcolor{blue!18} 2.00 & --- & \cellcolor{blue!36} 3.00 & \cellcolor{blue!20} 2.64 & \cellcolor{blue!21} 2.67 & \cellcolor{blue!31} 3.50 & --- & --- \\
Personality traits & \cellcolor{blue!28} 2.56 & \cellcolor{blue!48} 3.67 & \cellcolor{blue!28} 2.67 & \cellcolor{blue!36} 3.00 & \cellcolor{blue!18} 2.00 & \cellcolor{blue!14} 1.80 & \cellcolor{blue!52} 4.00 & \cellcolor{blue!22} 2.20 & \cellcolor{blue!21} 2.65 & \cellcolor{blue!31} 3.50 & \cellcolor{blue!25} 3.00 & \cellcolor{blue!12} 2.00 & --- \\
Travel information & \cellcolor{blue!17} 1.95 & \cellcolor{blue!11} 1.60 & \cellcolor{blue!27} 2.50 & \cellcolor{blue!15} 1.83 & \cellcolor{blue!12} 1.67 & --- & --- & --- & \cellcolor{blue!11} 1.88 & --- & \cellcolor{blue!21} 2.67 & --- & --- \\
\bottomrule
\end{tabular}
\end{table*}

\noindent Q41. What made you feel you had (or did not have) this level of control over preventing further sharing?

\noindent Q42. \textit{[Attention-check item]}




\noindent Q43. \textit{[Displayed if the person was aware of the sharing and was not comfortable with it]} You indicated that this person was aware that you shared their information with the LLM system and was not comfortable with it. How did you respond to their reaction?

\noindent Q44. \textit{[Displayed following Q43]} In response, did you take any steps regarding the information you had shared or the LLM system you used?

\noindent Q45. \textit{[Displayed following Q44]} Please briefly explain your answer above. If you did not take any steps, why not? If you did, did those steps resolve the situation?

\noindent Q46. \textit{[Displayed if Q14 = No]} If the other person became aware of the sharing and was unhappy about it, how would you respond to them?

\noindent Q47. \textit{[Displayed following Q46]} Would you take any steps regarding the information you had shared or the system you used?

- Yes

- No

\noindent Q48. \textit{[Displayed if Q47 = No]} Why not? Please briefly explain your answer.

\noindent Q49. \textit{[Displayed if Q47 = Yes]} What steps would you take, and to what extent do you think the LLM system would support you in doing so? Why or why not?

\noindent Q50. Were there any specific features or options in the system that you felt could help address the situation or protect the other person's privacy? Please describe them.

\noindent Q51. What features or options, if any, do you think this LLM system should provide to better help users protect other people's privacy in the future?

\noindent Q52. How often did you share information about other people with an LLM system?

- This only happened once

- Rarely

- Sometimes

- Often

\noindent Q53. IUIPC

\noindent Q54. VOPP

\noindent Q55. Please indicate how strongly you disagree or agree with the following statements.

- I generally trust LLM systems to handle information appropriately.

- I feel comfortable relying on LLM systems for tasks that involve sensitive or personal information.

- I trust LLM systems to act in my best interests when processing information.

\noindent Q56. Has taking part in today's study made you think differently about privacy or about how you might use LLM systems in the future?

\noindent Q57. Please write any questions or feedback about the survey below.

\subsection{Prevalence Check}\label{appendix:prevalencecheck}

We conducted a separate supplementary survey with 150 LLM users who were not screened for previously disclosing another person's information. Participants were recruited independently from the main sample but followed the same eligibility and quota criteria (see \S\ref{sec:procedure}): they were adults residing in the United States or the United Kingdom, were fluent in English, had previously used an LLM-based system, and were balanced across country and gender. Participants were asked whether they had ever included information about another real person in an interaction with an LLM system. Those who reported having done so were then asked how frequently this had occurred.

Overall, 131 of the 150 participants (87.3\%, Wilson 95\% CI [81.1\%, 91.7\%]) reported having disclosed another person's information to an LLM at least once. Among these participants, 19 (14.5\%) reported doing so often, 46 (35.1\%) sometimes, 52 (39.7\%) rarely, and 14 (10.7\%) only once. These findings indicate that such disclosure was both common and recurrent within this supplementary sample. They support the main study's focus on concrete disclosure incidents and position interdependent privacy as a routine feature of everyday LLM use rather than an exceptional case.

\subsection{Codebooks}\label{appendix:codebook}


To support open science, 
the complete set of question-level codebooks is available in a \textcolor{blue}{\href{https://github.com/Elocinacademia/InterdependentPrivacyLLM_UserStudy}{repository}}.

\end{document}